\documentclass[a4paper,10pt]{article}

\pdfoutput=1

\usepackage{jheppub}
\usepackage[T1]{fontenc}
\usepackage{amssymb,amsmath,graphicx,latexsym,amsthm,slashed,amsxtra,overpic,bbm,bm,epsfig,subfigure,mathrsfs, float}
\usepackage[compat=1.1.0]{tikz-feynman}
\graphicspath{{Figures/}{Paper_Self-interactions/Figures/}}

\usepackage{flafter} 
\usepackage{placeins} 
\usepackage[normalem]{ulem}

\def\beq{\begin{equation}}
\def\eeq#1{\label{#1}\end{equation}}
\def\eeqn{\end{equation}}
\def\beqa{\begin{eqnarray}}
\def\eeqa#1{\label{#1}\end{eqnarray}}
\def\eeqan{\end{eqnarray}}

\def\leqn#1{(\ref{#1})}

\newcommand{\centeron}[2]{{\setbox0=\hbox{#1}\setbox1=\hbox{#2}\ifdim
		\wd1>\wd0\kern.5\wd1\kern-.5\wd0\fi \copy0
		\kern-.5\wd0\kern-.5\wd1\copy1\ifdim\wd0>\wd1
		\kern.5\wd0\kern-.5\wd1\fi}}
\newcommand{\ltap}{\>\centeron{\raise.35ex\hbox{$<$}}
	{\lower.65ex\hbox{$\sim$}}\>}
\newcommand{\gtap}{\>\centeron{\raise.35ex\hbox{$>$}}
	{\lower.65ex\hbox{$\sim$}}\>}
\newcommand{\gsim}{\mathrel{\gtap}}
\newcommand{\lsim}{\mathrel{\ltap}}

\title{Dark matter self-interactions from quantum forces}

\author[a,b]{Steven Ferrante,}
\author[a]{Maxim Perelstein,}
\author[a]{Chinhsan Sieng,}
\author[a]{and Bingrong Yu}

\affiliation[a]{Department of Physics, LEPP, Cornell University, Ithaca, NY 14853, USA}
\affiliation[b]{Department of Physics, University of Toronto, Toronto, ON, M5S 1A7, Canada}

\emailAdd{steven.ferrante@utoronto.ca}
\emailAdd{m.perelstein@cornell.edu}
\emailAdd{cs2284@cornell.edu}
\emailAdd{bingrong.yu@cornell.edu}

\abstract{Self-interacting dark matter is a well-motivated solution to the
small-scale puzzles of cold dark matter. The cross sections it requires are so
large that, for weak-scale dark matter, self-scattering through a light mediator is inherently non-perturbative, even at small couplings. If the mediator couples to much lighter particles, their pair exchange generates a quantum force that falls off as a power law at distances where the tree-level Yukawa is exponentially suppressed. We show that, despite its loop suppression, this quantum force can dominate low-energy scattering. This is because strong low-energy scattering is controlled primarily by the \emph{size} of the interaction region rather than the \emph{strength} of the force. The power-law tail extends this region far beyond the logarithmically growing Yukawa core, enhancing the
cross section by much more than the naive loop factor. We illustrate this
mechanism with the $1/r^5$ potential from light fermion pair exchange,
although it applies more generally to particles of other spins and Lorentz
structures. Using a piecewise potential that captures the short- and
long-distance behavior of the full one, we derive closed-form scattering lengths at low energy and identify when the quantum force becomes dominant. For repulsive scattering, the
enhancement grows with the dark-matter-to-mediator mass ratio until limited by unitarity. For attractive scattering, the quantum force introduces additional resonances, while the resonance-averaged cross section follows the repulsive enhancement.
These effects can significantly shift the parameter space preferred by
small-scale structure, showing that quantum forces should be taken into account
in self-interacting dark matter phenomenology.}

\begin{document}
\maketitle

\section{Introduction}
\label{sec:intro}

The collisionless cold dark matter (DM) model describes the large-scale
structure of the Universe remarkably well. However, its predictions on
galactic and sub-galactic scales have long been in tension with observations,
from the cores of dwarf and low-surface-brightness galaxies to the diversity
of rotation curves~\cite{Bullock:2017xww,Tulin:2017ara}. Self-interacting dark
matter (SIDM)~\cite{Spergel:1999mh} offers an economical resolution. If DM
particles $\chi$ of mass $m_\chi$ scatter elastically on these scales with a
transfer cross section per unit mass
$\sigma_T/m_\chi\sim0.1$--$10~\mathrm{cm^2/g}$, the resulting heat transport
thermalizes the inner regions of halos. A velocity-dependent cross section,
naturally generated by a light mediator, keeps cluster-scale constraints under
control~\cite{Feng:2009hw,Buckley:2009in,Loeb:2010gj,Tulin:2013teo,Kaplinghat:2015aga}.\footnote{Velocity dependence can also arise without a light mediator, e.g.,
from a resonance~\cite{Chu:2018fzy} or a finite DM size~\cite{Chu:2018faw}.}

A cross section of this size is remarkably large: per unit mass it is comparable to that of low-energy nucleon--nucleon scattering, $\sigma_{np}/m_n\sim10~\mathrm{cm^2/g}$. 
Suppose that the
self-interaction is mediated by a boson $A$ of mass $m_A$, which generates a
Yukawa potential $V(r)= \pm \alpha_\chi e^{-m_A r}/r$ with coupling strength
$\alpha_\chi$ and range $m_A^{-1}$. Scattering of DM particles in this potential is controlled by the
dimensionless parameter
\begin{equation}
  g \equiv \frac{\alpha_\chi m_\chi}{m_A}\,,\label{eq:gdef}
\end{equation}
which compares the force range to the Bohr radius of the two-body system, $(\alpha_\chi m_\chi)^{-1}$.
For $g\ll1$, the Born approximation applies, and the low-energy cross section is
$\sigma \simeq 4\pi g^2/m_A^2$, that is, the geometric area $4\pi/m_A^2$ set by the range
of the force, suppressed by $g^2$.
The Born regime can therefore reach the SIDM target only if the
geometric cross section per unit mass, $4\pi/(m_A^2 m_\chi)$, exceeds it.
Eliminating $m_A$ with the condition $\sigma/m_\chi \simeq 1~\mathrm{cm^2/g}$ gives
\begin{equation}
  g \simeq 4\,\alpha_\chi^{1/2}\left(\frac{m_\chi}{\rm GeV}\right)^{3/4},
\end{equation}
so a perturbative description ($g\lesssim 1$) requires
$\alpha_\chi \lesssim 0.05\,({\rm GeV}/m_\chi)^{3/2}$. Born-regime SIDM is thus
confined to light DM with very weak couplings; for example, $m_\chi\sim1$~GeV
and $m_A\sim1$~MeV give $g\sim10^{-2}$, with $\alpha_\chi\sim10^{-5}$. For
heavier DM, or for couplings that are small but not tiny, the preferred
parameter space lies outside the Born regime, and the cross section must be
obtained by solving the Schr\"odinger equation
non-perturbatively~\cite{Feng:2009hw,Tulin:2013teo,Colquhoun:2020adl}.
This non-perturbative dynamics is driven by the large mass ratio
$m_\chi/m_A$ rather than by a large coupling:  for $m_\chi\sim100$~GeV, already
$\alpha_\chi\sim10^{-4}$ gives $g\gtrsim1$. In other words, the underlying quantum field theory (QFT) is in the perturbative regime, with all couplings $\lsim 1$. The non-perturbative (or beyond-Born) dynamics in the non-relativistic quantum mechanics (QM) limit is due to the presence of a long-range force. This is the situation that we will consider in this paper.\footnote{This differs from the strongly coupled regime of Ref.~\cite{Grossman:2025jub}, where a dense source makes the force itself non-perturbative, so that it must be computed beyond the Born approximation. Here the force is perturbative, and only the two-body scattering is non-perturbative.}

In the existing studies of SIDM~\cite{Tulin:2017ara}, the potential is almost always taken to be the tree-level
Yukawa interaction. Quantum corrections to the potential are usually dismissed
as small. If the mediator also couples to a
light particle $\psi$ with strength $\alpha_\psi$, one would naively expect the $\psi$ loop to modify the potential only by a relative
amount of order the loop factor
\begin{equation}
  \epsilon \equiv \frac{\alpha_\psi}{4\pi} \ll 1
\end{equation}
for any perturbative microscopic coupling, $\alpha_\psi \lesssim 1$. However, when $\psi$ is much lighter than the mediator, $m_\psi\ll m_A$, the tree-level and loop-level potentials contribute qualitatively differently to the non-relativistic scattering cross-section. In this regime, the exchange of a $\psi$ pair generates a long-range
\emph{quantum force}: a potential that falls off as a power of $r$ rather than exponentially. For example, if $\psi$ is an effectively massless
fermion coupled to $A$, the one-loop potential at distances $r\gg1/m_A$ behaves
as
\begin{equation}
  V_{\rm loop}(r) \sim \frac{C_5}{r^5}\,,\qquad
  C_5 \sim \frac{\alpha_\chi\alpha_\psi}{\pi m_A^4}\,,
\end{equation}
up to distances $r\sim1/m_\psi$, whereas the tree-level Yukawa potential is
exponentially suppressed there. 
The tail arises from the discontinuity of the $\psi$ loop across its
two-particle cut, i.e.\ from the part of the amplitude that is non-analytic in
the momentum transfer. It is therefore determined by infrared physics alone
and, unlike the short-distance part of the loop, cannot be absorbed into a
redefinition of $\alpha_\chi$.

We stress that such a quantum force differs in two essential ways from a
generic power-law potential in QM. First, its coefficient is not
a free parameter: it is fixed by the microscopic couplings of a perturbative
QFT. Second, it is not genuinely singular: the
same microscopic theory determines the potential at all distances, and in the
example above the loop reduces at $r\lesssim1/m_A$ to a logarithmic correction
of the Coulomb-like tree-level potential (Sec.~\ref{subsec:uv}). A singular
$1/r^n$ potential in QM, by contrast, requires an ad hoc
short-distance regularization, on which the scattering amplitudes generally depend.
Here the short-distance behavior is fixed by the  UV theory itself, so no such
ambiguity arises.
The quantum origin of the tail is also manifest in the classical limit: at
fixed classically measurable charges and mediator mass, the tree-level Yukawa
potential survives as $\hbar\to0$, while the loop-induced potential vanishes
(Appendix~\ref{app:quantumVSclassical}). Although the picture developed below
applies to any long-range tail $V\propto1/r^n$ with $n>2$, which can arise from
the exchange of pairs of light particles with various spins and Lorentz
structures~\cite{Fichet:2017bng,Banks:2020gpu}, we focus on $n=5$ for concreteness, as this is the potential generated by a pair of massless fermions.

Quantum forces of this type have been studied extensively, most prominently as
the ``neutrino force''~\cite{Feinberg:1968zz,Hsu:1992tg,Grifols:1996fk},
in which $\psi$ is a Standard Model neutrino, with interesting applications to finite-density
environments~\cite{Horowitz:1993kw, Ferrer:1998ju,Ferrer:1999ad, Ghosh:2022nzo,Blas:2022ovz,Ghosh:2024qai,Ittisamai:2025oxf},  fifth-force searches~\cite{Segarra:2020rah,Costantino:2020bei}, and
atomic
systems~\cite{Dzuba:2017cas,Ghosh:2019dmi,Dzuba:2022vrv,Munro-Laylim:2022fsv,Bernabeu:2023ulb,Ghosh:2024ctv,Ghosh:2025ole}.\footnote{Quantum forces from mediators of other spins or Lorentz structures
have also received much recent attention, in particular in the presence of an
ultralight DM background; see,
e.g., Refs.~\cite{VanTilburg:2024xib,Barbosa:2024pkl,Grossman:2025cov,Cheng:2025fak,Gan:2025nlu,Ferrante:2025lbs,Cheng:2025ern,Bouley:2026frx,Yin:2026rfe,Gan:2026pkx}.} More recently, they have attracted growing interest in DM physics, in both
annihilation~\cite{Coy:2022cpt,Ferrante:2025lbs} and elastic
scattering~\cite{Orlofsky:2021mmy,Wang:2026cyl}. However, their role in
non-perturbative DM elastic scattering, in particular an analytical
understanding of the enhancement and of the competition between the long-range
quantum force and the tree-level Yukawa force, has not been systematically
explored. This is the main motivation of the present work. 
In the following we treat
$\psi$ as a generic massless fermion, and we discuss whether it can be
identified with the neutrino in Sec.~\ref{sec:SIDM}.

\subsection{Summary of the main result}

\begin{figure}[t]
  \centering
  \includegraphics[width=\textwidth]{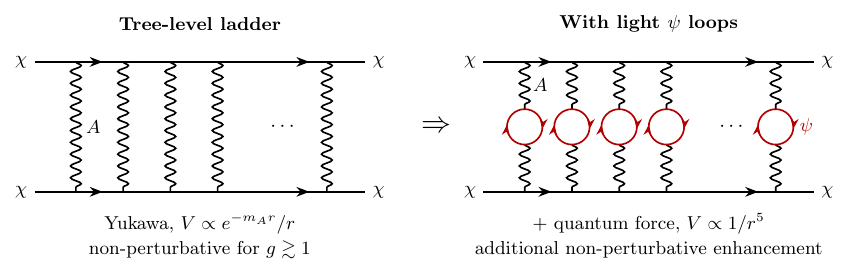}
\caption{Schematic illustration of the mechanism. The non-relativistic
potential follows from matching single-mediator exchange in QFT; solving the
Schr\"odinger equation then resums the ladder of such exchanges responsible
for DM elastic scattering. \emph{Left:} tree-level exchange of $A$ gives a
Yukawa potential, and for $g\equiv\alpha_\chi m_\chi/m_A\gtrsim1$ the
scattering is non-perturbative even at weak coupling, as is standard in SIDM.
\emph{Right:} light-$\psi$ loops in each rung (which implicitly includes the
tree-level exchange) add the long-range $1/r^5$ quantum force. Once this tail
is strong at the edge of the tree-level core, it gives an additional
non-perturbative enhancement on top of the Yukawa scattering.}
  \label{fig:schematic}
\end{figure}

In this paper we show that, in the non-perturbative regime ($g\gtrsim1$)
relevant for SIDM, a loop-suppressed quantum force can change the elastic cross
section by much more than $\mathcal{O}(\epsilon)$. Denoting by
$\sigma_{\rm tree}$ and $\sigma_{\rm tree+loop}$ the elastic cross sections
computed with the tree-level potential and with the full potential, including
the one-loop contribution, we find
\begin{equation}
  \frac{\sigma_{\rm tree+loop}}{\sigma_{\rm tree}} \gg 1 + \epsilon\,,\label{eq:parametric}
\end{equation}
even though all microscopic couplings remain perturbative and the potential
itself is reliably computed at one loop. We emphasize that $\sigma_{\rm tree}$
is itself computed non-perturbatively, beyond the Born approximation. 
Eq.~(\ref{eq:parametric}) therefore describes an \emph{additional}
non-perturbative enhancement on top of an already non-perturbative Yukawa core (see  Fig.~\ref{fig:schematic}). 

The mechanism is simple. Consider a repulsive potential first, as in $\chi\chi$
scattering through vector exchange, at low relative momentum, where
$\sigma\simeq4\pi a^2$ is fixed by the $s$-wave scattering length $a$. A strong
repulsive potential $V(r)$ expels the low-energy wavefunction, which inside the
classically forbidden region is suppressed as
$u(r) \propto \exp[-\int_r^\infty {\rm d}r'\sqrt{2\mu V(r')}\,]$ with $\mu=m_\chi/2$ the reduced mass. This region acts as an
effective hard core, whose radius is set by $\int_a^\infty {\rm d}r\sqrt{2\mu V}\sim 1$.
The scattering length thus measures the \emph{size} of the excluded region
rather than the strength of the potential. For a power-law tail
$V_{\rm loop}=C_n/r^n$ with $C_n \sim \alpha_\chi \alpha_\psi /(\pi m_A^{n-1})$, the condition reduces to $2\mu V(a)\,a^2\sim1$: the
potential energy at $r=a$ balances the kinetic energy of localizing the
particles there. 
This gives $m_A a\sim(\alpha_\psi g/\pi)^{1/(n-2)}$, a
size growing as a power of $g$.\footnote{The exact result is
$a=\nu^{2\nu}\Gamma(1-\nu)/\Gamma(1+\nu)\,(2\mu C_n)^{\nu}$ with $\nu\equiv1/(n-2)$,
giving a prefactor $0.73$ for $n=5$.} 
For the Yukawa potential, by contrast,
the action accumulates only over the screening length $1/m_A$, so the
tree-level size grows logarithmically, $m_A a\sim \ln g$. Since
$\sigma\propto a^2$, we find
\begin{equation}
  \frac{\sigma_{\rm tree+loop}}{\sigma_{\rm tree}}
  \sim\frac{\left(\frac{\alpha_\psi}{\pi} g\right)^{\frac{2}{n-2}}}{\ln^2 g}\,,
  \label{eq:parametric2}
\end{equation}
which grows without bound at large $g$ for any $n>2$.
The loop factor enters only through $(\alpha_\psi/\pi)^{2/(n-2)}$ and is compensated
by the large parameter $m_\chi/m_A$ hidden in $g$. Let $a_{\rm T}$ and $a_{\rm TL}$ denote the
scattering lengths of the tree-level and the full potential, respectively. The enhancement switches on
once the tail is itself strong at the edge of the tree-level core,
$2\mu V_{\rm loop}(a_{\rm T})\,a_{\rm T}^2\gtrsim1$, i.e.\
$\alpha_\psi g/\pi\gtrsim(m_A a_{\rm T})^{n-2}$ up to an $\mathcal{O}(1)$ coefficient.
It is genuinely non-perturbative: in the Born regime, $g\ll1$, the same loop
changes the cross section only by $\mathcal{O}(\epsilon)$.

For an attractive potential, as in $\chi\bar\chi$ scattering, the long-range
tail defines the same region, but the wavefunction inside it oscillates rather
than decays. Seen from outside, the region again acts as an object of the same
size, now returning the wave with a phase accumulated inside it, which depends
on the short-distance details~\cite{Gribakin:1993gf}. The
scattering length then diverges whenever a bound state crosses threshold, and
the tail contributes its own family of such resonances on top of the tree-level
ones. Averaged logarithmically over this resonance comb, the attractive
scattering length equals the repulsive one exactly (Sec.~\ref{sec:attractive}). So, for the attractive potential, the cross section away from resonant peaks 
exhibits the enhancement in Eq.~\leqn{eq:parametric2}.
Individual loop-induced resonances can enhance it by much larger factors.

At finite relative momentum $k=\mu v$, with $v$ the relative velocity, the non-perturbative growth of the cross section with $g$ saturates once $k\,a_{\rm TL}\gtrsim1$, due to unitarity.\footnote{At finite momentum $k$, unitarity
caps the $s$-wave cross section at $4\pi/k^2$, so
$\sigma_{\rm tree+loop}/\sigma_{\rm tree}\lesssim1+(k a_{\rm T})^{-2}$. For a
$1/r^n$ tail this limits the repulsive enhancement to roughly
$(\alpha_\chi\alpha_\psi/v)^{2/(n-1)}/\ln^2 g$.} For typical model parameters, the saturation effect is important at dwarf-galaxy velocities, leading to a less enhanced cross section compared to the scaling in Eq.~\leqn{eq:parametric2}. The effect of the quantum force is nevertheless large
compared with the naive $\mathcal{O}(\epsilon)$ expectation, and large enough
to shift the SIDM-preferred parameter space. 

This picture also clarifies recent results on Sommerfeld enhancement in
singular potentials. For a singular potential derived in an effective theory
with cutoff $\Lambda$, Ref.~\cite{Bhattacharya:2026sfe} found that a large
enhancement at weak coupling requires a hierarchy $\Lambda\ll m_\chi$, together
with $m_\chi v\lesssim\Lambda$ for the effective theory to apply, consistent
with the earlier analysis of quantum forces in Ref.~\cite{Ferrante:2025lbs}.
This hierarchy is the singular-potential counterpart of our condition $g\gtrsim1$.
In both cases the potential is non-perturbative when $V/K\sim 2\mu V(r)r^2\gtrsim1$ at
the radius where this quantity is strongest.

For the Yukawa potential this is its range
$r\sim1/m_A$, and the condition becomes $g\gtrsim1$. For a singular tail
$C_n/r^n$ with $C_n=c/\Lambda^{n-1}$, it is the inner cutoff $r\sim1/\Lambda$, and
the condition becomes $m_\chi\gtrsim\Lambda/c$. Either way, a large interaction range (compared to the DM Compton wavelength)
compensates for a small coupling. However, since the scattering length probes
the outermost structure of the potential, an opaque tail screens the core, so
the elastic cross section, unlike the Sommerfeld factor, becomes less sensitive to
the short-distance physics. 

\subsection{Approach and outline}
In this paper we make this mechanism explicit, starting from a perturbative,
UV-complete QFT model in which the non-relativistic potential (tree plus one-loop) scales as $1/r$ at short distances and as $1/r^5$ at long distances. In addition to working numerically with the full potential, we find it useful to consider a piecewise-continuous approximation
one: a pure Coulomb core, which captures the tree-level interaction, joined at
a crossover radius $r_c$ to the asymptotic $1/r^5$ tail. The crossover radius is
fixed by requiring the core alone to reproduce the scattering length of the
tree-level Yukawa potential. The key advantage of this construction is that,
in the zero-momentum limit, the piecewise potential is \emph{exactly solvable}:
the Schr\"odinger equation reduces to a Bessel equation in each region, and
matching the two solutions at $r_c$ yields the $s$-wave scattering length in
closed form for both signs of the potential with no further approximation.
The resulting expressions show directly how the inner core is screened behind
the outer tail, and they agree with the numerical solution of the full
potential wherever the tail controls the scattering. In the repulsive channel
($\chi\chi\to\chi\chi$) the cross section is a smooth function of the
couplings, while in the attractive channel ($\chi\bar\chi\to\chi\bar\chi$) it
exhibits the interleaved tree-level and loop-induced resonance combs described
above.
 
We then apply these results to DM self-interactions. Solving the full potential
numerically with all partial waves, we map the regions of the $(m_A,m_\chi)$
plane in which the velocity-averaged transfer cross section lies in the range
preferred by small-scale structure, for both the repulsive and the attractive
channel. Comparing them with the tree-level prediction isolates the effect of
the quantum force. We also discuss the constraints on the light fermion,
including whether $\psi$ can be a Standard Model neutrino.

The rest of the paper is organized as follows. In Sec.~\ref{sec:framework} we
introduce the UV model, derive the full potential, and construct the piecewise
approximation. Sections~\ref{sec:repulsive} and~\ref{sec:attractive} present the
results for DM elastic scattering in the repulsive and attractive
channels, respectively. In both cases, we obtain analytical results with the piecewise potential, and compare them with the numerical treatment of the full potential.
Section~\ref{sec:SIDM} discusses the implications for SIDM, and we conclude in
Sec.~\ref{sec:conclusions}. Although we focus on elastic scattering, the same
formalism applies directly to DM annihilation: Appendix~\ref{app:sommerfeld}
collects closed-form results for the $s$-wave Sommerfeld factor from quantum
forces, complementing the numerical results of Ref.~\cite{Ferrante:2025lbs}. More analytical calculation details for repulsive and attractive channels are collected in Appendices~\ref{app:rep}--\ref{app:att-avg}. 

\section{UV origin and analytical description of the quantum force}
\label{sec:framework}

The key idea of this work is that a quantum loop correction to a non-relativistic potential, although small at short
distances, can dominate at large distances, where the tree-level force is
exponentially screened. This loop-level effect can thereby substantially modify non-perturbative
scattering, far in excess of the level naively expected in perturbative QFT. To make this mechanism analytically transparent, we approximate the
full potential by a piecewise one that preserves its short- and long-distance
behavior. This isolates the origin of the enhancement without relying on the
detailed shape of the potential in the transition region. 

For concreteness, we consider a weakly coupled model with a massive vector
mediator as a UV benchmark. Exchange of the vector produces a Yukawa force,
while a light-fermion loop generates a longer-range quantum force. The model
contains both a repulsive ($\chi\chi\to\chi\chi$) and an attractive
($\chi\bar\chi\to\chi\bar\chi$) channel, allowing us to study the enhancement
for either sign of the interaction. The formalism
developed in this section readily extends to quantum forces arising from
particles of other spins and Lorentz structures.

\subsection{UV model and full potential}
\label{subsec:uv}

Consider two Dirac fermions, $\chi$ and $\psi$, coupled to a massive
Abelian vector $A_\mu$,
\begin{equation}
  \mathcal{L}_{\rm int}
  =g_\chi\bar\chi\gamma^\mu\chi A_\mu
  +g_\psi\bar\psi\gamma^\mu\psi A_\mu\,.
  \label{eq:Lint}
\end{equation}
We identify $\chi$ with DM and take $\psi$ to be effectively massless
over the distances relevant for scattering. The vector mass may arise from a Higgs or Stueckelberg mechanism; additional states associated with its origin are assumed not to generate a comparable long-range interaction.
We use $\hbar=c=1$ and
define
\begin{equation}
  \alpha_i\equiv\frac{g_i^2}{4\pi}\,,\qquad
  \mu=\frac{m_\chi}{2}\,,\qquad k=\mu v\,,
  \qquad i=\chi,\psi\,,
  \label{eq:parameters}
\end{equation}
where $\mu$ and $v$ are the reduced mass and relative velocity of the
scattering DM particles.

The leading spin-independent potential for non-relativistic DM scattering contains a tree-level Yukawa
interaction and a quantum correction from the light-fermion loop (see Fig.~\ref{fig:schematic}),
\begin{align}
  V_{\rm full}^{(s)}(r)
    &=s\bigl[V_{\rm tree}(r)+V_{\rm loop}(r)\bigr]\,,
    \label{eq:Vfull}\\[0.8em]
  V_{\rm tree}(r)
    &=\frac{\alpha_\chi}{r}e^{-x}\,,\quad x\equiv m_A r\,,
    \label{eq:Vtree}\\[0.8em]
  V_{\rm loop}(r)
    &=-\frac{\alpha_\chi\alpha_\psi}{3\pi r}\mathcal{F}(x)\,,
    \quad
  \mathcal{F}(x)
    \equiv e^x(2+x)\operatorname{Ei}(-x)
      +e^{-x}(2-x)\operatorname{Ei}(x)+2\,.
    \label{eq:Vloop}
\end{align}
Here $s=+1$ for the repulsive $\chi\chi$ channel and $s=-1$ for the
attractive $\chi\bar\chi$ channel, and ${\rm Ei}(x) \equiv - \int_{-x}^\infty {\rm d}t\,\frac{e^{-t}}{t}$ is the
exponential integral function. The loop potential follows from the discontinuity part of the light-fermion
loop~\cite{Xu:2021daf,Ghosh:2024ctv}, and is therefore independent of the scheme used to renormalize the short-distance physics.
We call Eq.~\eqref{eq:Vfull} the full potential to distinguish its smooth
radial dependence from the piecewise approximation introduced below. The potential $V_{\rm tree}$ is purely classical, while $V_{\rm loop}$ is genuinely quantum and vanishes in the classical limit (see Appendix~\ref{app:quantumVSclassical}).

At short distances, the loop contribution becomes
\begin{equation}
  V_{\rm loop}(r)=
  \frac{\alpha_\chi}{r}\frac{2\alpha_\psi}{3\pi}
  \left[
    2\ln\frac{1}{m_A r}-1-2\gamma_{\rm E}
    +\mathcal{O}(x^2\ln x)
  \right],
  \qquad x\ll1\,,
  \label{eq:short}
\end{equation}
where $\gamma_{\rm E} \approx 0.577$ is Euler's constant. Thus, as long as the logarithm remains perturbative, the quantum force acts only as a (perturbative) radiative correction to the tree-level potential.

The situation changes at large distances:
\begin{equation}
  V_{\rm loop}(r)=\frac{C_5}{r^5}
  \left[1+\mathcal{O}(x^{-2})\right],\qquad
  C_5\equiv\frac{8\alpha_\chi\alpha_\psi}{\pi m_A^4}>0\,,
  \qquad x\gg1\,.
  \label{eq:tail}
\end{equation}
While $V_{\rm tree}$ is exponentially screened, the light
fermion pair produces a power-law tail. The quantum force therefore
eventually dominates, despite its loop suppression. For a nonzero
$m_\psi$, this behavior holds over
$m_A^{-1}\ll r\ll m_\psi^{-1}$, beyond which the tail is also
exponentially suppressed.

Small microscopic couplings ensure that the potential can be calculated in a
perturbative QFT, but they do not guarantee weak scattering. Repeated
interactions, described by the Schr\"odinger equation, can already make
the tree-level scattering non-perturbative. The quantum tail can then
modify this scattering further by extending the range of the force.

\subsection{An analytically solvable piecewise potential}
\label{sec:method}

\begin{figure}[t]
\centering
\includegraphics[width=\textwidth]{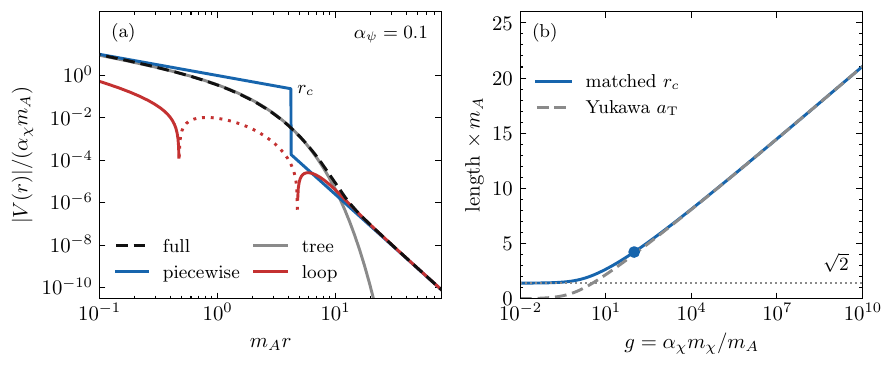}
\caption{(a)~Magnitude of the full potential~\eqref{eq:Vfull} (black dashed), its tree-level (grey) and one-loop (red)
parts for $\alpha_\psi=0.1$, and the piecewise model~\eqref{eq:piecewise} (blue) for $g=10^2$ ($m_A r_c = 4$). The dotted section of the red line indicates the region where the loop potential changes sign.
(b)~Matched crossover radius $r_c(g)$ (blue) and tree-level Yukawa scattering length $a_{\rm T}$ (grey dashed); the dot marks $g=10^2$ and the dotted line shows the Born limit $m_A r_c=\sqrt{2}$. (See Sec.~\ref{sub:matching} for details to determine $r_c(g)$.)
}
\label{fig:sec2-potential}
\end{figure}

The full potential~\eqref{eq:Vfull} has two simple limits: a tree-level Coulomb core at $r\ll1/m_A$, where the loop is a small correction [Eq.~\eqref{eq:short}], and a loop-induced $1/r^5$ tail at $r\gg1/m_A$ [Eq.~\eqref{eq:tail}]. We approximate it by joining these two asymptotes at a crossover radius $r_c$,
\begin{align}
V(r)=
\begin{cases}
\dfrac{C_{\rm tree}}{r}\,, & 0<r<r_c\,,\\[6pt]
\dfrac{C_{\rm loop}}{r^{5}}\,, & r>r_c\,,
\end{cases}
\label{eq:piecewise}
\end{align}
with leading-order UV coefficients
\begin{equation}
  C_{\rm tree}=s\alpha_\chi\,,\qquad
  C_{\rm loop}=s C_5\,.
  \label{eq:UVmap}
\end{equation}
Since the outer branch is the exact long-distance tail of the loop potential, the only modeling parameter is $r_c$, which we fix in Sec.~\ref{sub:matching}. Figure~\ref{fig:sec2-potential}(a) compares this piecewise model with the full potential.

For each partial wave $\ell$, the reduced radial wavefunction $u_\ell\equiv rR_\ell(r)$ obeys
\begin{align}
\frac{{\rm d}^2 u_\ell}{{\rm d}r^2} - \left[\frac{\ell(\ell+1)}{r^2} + 2\mu\, V(r) - k^2 \right] u_\ell = 0\,.
\label{eq:schrodinger}
\end{align}
Because halo DM particles are slow ($v\sim10^{-4}$--$10^{-2}$), scattering is $s$-wave dominated whenever the de~Broglie wavelength $1/k$ exceeds the interaction range. We therefore solve Eq.~\eqref{eq:schrodinger} at $\ell=0$ and $k=0$, restoring the leading momentum dependence at the end. On each branch of Eq.~\eqref{eq:piecewise}, $V=C\,r^{-n}$ ($n\neq2$) is a pure power law, and the substitution
\begin{align}
\xi \equiv \frac{2}{|n-2|}\sqrt{2\mu|C|}\, r^{(2-n)/2}\,, \qquad w \equiv \xi^{1/(n-2)}\, u\,,
\label{eq:substitutions}
\end{align}
reduces Eq.~\eqref{eq:schrodinger} to a Bessel equation of order $\eta=1/|n-2|$,
\begin{align}
\frac{{\rm d}^2 w}{{\rm d}\xi^2} + \frac{1}{\xi}\frac{{\rm d}w}{{\rm d}\xi} - \left({\rm sgn}(C) + \frac{\eta^2}{\xi^2}\right)w = 0\,,
\label{eq:bessel-general}
\end{align}
with $\eta=1$ in the core and $\eta=1/3$ in the tail.\footnote{For $\ell\neq0$ the order becomes $\eta=(2\ell+1)/|n-2|$, and the same matching applies.} The solutions are the monotonic modified Bessel functions $I_\eta,K_\eta$ for a repulsive potential ($C>0$) and the oscillatory Bessel functions $J_\eta,Y_\eta$ for an attractive one ($C<0$). The solution $u(r)$ is uniquely fixed by the following boundary conditions:
\begin{enumerate}
\item regularity at the origin, $u(0)=0$,
\item continuity of $u(r)$ and $u'(r)$ at $r_c$, and
\item the asymptotic free-wave form
\begin{align}
u(r)\xrightarrow[r\to\infty]{} r - a\,,
\label{eq:free-wave}
\end{align}
which defines the $s$-wave scattering length $a$ via the low-energy phase shift $\delta_0\to-ka$.
\end{enumerate}
The matched solution depends on the masses and couplings only through the values of $\xi$ at $r_c$,
\begin{align}
Z_{\rm tree}
&\equiv 2\sqrt{2\mu |C_{\rm tree}|\,r_c}
=\int_0^{r_c}\!{\rm d}r\,\sqrt{2\mu |V(r)|}\,,\\
Z_{\rm loop}
&\equiv \frac23\sqrt{\frac{2\mu |C_{\rm loop}|}{r_c^3}}
=\int_{r_c}^{\infty}\!{\rm d}r\,\sqrt{2\mu |V(r)|}\,,
\label{eq:Z1Z2-def}
\end{align}
which are the zero-energy WKB actions across the core and the tail. A region with $Z\ll1$ is perturbative (transparent), whereas one with $Z\gg1$ is non-perturbative (opaque if repulsive, or supporting multiple oscillations if attractive). Using Eq.~\eqref{eq:UVmap} and $\mu=m_\chi/2$,
\begin{equation}
Z_{\rm tree}=2\sqrt{g\,m_A r_c}\,,
\qquad
Z_{\rm loop}
=\frac{4}{3}\sqrt{\frac{2\alpha_\psi\, g}{\pi(m_A r_c)^3}}\,, \qquad \text{with $g \equiv \frac{\alpha_\chi m_\chi}{m_A}$}\,.
\label{eq:Z-UV}
\end{equation}
Both scale as $\sqrt g$, so a large mass ratio $m_\chi/m_A\gg1$ can drive both the core and the tail into the non-perturbative regime even when $\alpha_\chi,\alpha_\psi\ll1$.

Once the scattering length $a$ is obtained, the leading momentum dependence of
the $s$-wave elastic cross section follows from the zero-range truncation of the
effective-range expansion~\cite{Chu:2019awd}, $k\cot\delta_0 = -1/a + \mathcal{O}(k^2)$:
\begin{equation}
  \sigma(k) = \frac{4\pi}{k^2 + a^{-2}} \,.
  \label{eq:sigma_k} 
\end{equation}
This reduces to $\sigma(0) = 4\pi a^2$ at low momentum ($k|a| \ll 1$) and
saturates the $s$-wave unitarity bound $4\pi/k^2$ for $k|a| \gg 1$. Higher
partial waves enter once $k|a| \gtrsim 1$ and are included numerically when we
compare with the full potential.

Throughout, we denote results for the combined potential by $a_{\mathrm{TL}}$
and $\sigma_{\mathrm{tree+loop}}$, and their tree-only counterparts
($C_{\mathrm{loop}} = 0$) by $a_{\mathrm{T}}$ and $\sigma_{\mathrm{tree}}$.
As a byproduct, the same matched wavefunction determines the $s$-wave Sommerfeld
factor for DM annihilation, see Appendix~\ref{app:sommerfeld},
\begin{equation}
  S = |R(0) / R_{\text{free}}(0)|^2 \,,
  \label{eq:sommerfeld_def} 
\end{equation}
where $R_{\text{free}}(r) = 1$ is the wavefunction for a free theory where the potential $V=0$.

\subsection{Matching procedure for $r_c$}
\label{sub:matching}

Because the $1/r^5$ tail is exact, $r_c$ only determines how the truncated Coulomb core represents the tree-level Yukawa potential~\eqref{eq:Vtree}. We fix $r_c(g)$ by requiring the core alone to match the exact zero-energy repulsive Yukawa scattering length $a_{\rm T}^{\rm Yuk}(g)$,
\begin{equation}
r_c\,\frac{I_2(Z_{\rm tree})}{I_0(Z_{\rm tree})}
=a_{\rm T}^{\rm Yuk}(g)\,,
\qquad Z_{\rm tree}=2\sqrt{g\,m_Ar_c}\,.
\label{eq:rc-match}
\end{equation}
The left-hand side is the scattering length of a repulsive Coulomb core cut off at $r_c$ (Sec.~\ref{subsec:rep-closed}). For all
$g>0$, it increases monotonically with $r_c$, so
Eq.~\eqref{eq:rc-match} uniquely determines $m_A r_c$
[Fig.~\ref{fig:sec2-potential}(b)].

In the Born limit ($g\ll1$), the scattering length is proportional to
the volume integral of the potential. For the two repulsive potentials,
these integrals are
\begin{equation}
\int \mathrm{d}^3\mathbf r\,V(r)
=4\pi\int_0^\infty \mathrm{d}r\,r^2V(r)
=
\begin{cases}
4\pi\alpha_\chi/m_A^2\,, & \text{Yukawa}\,,\\[2pt]
2\pi\alpha_\chi r_c^2\,, & \text{truncated Coulomb}\,.
\end{cases}
\end{equation}
Equating the two gives a constant cross-over value, $r_c\to\sqrt{2} m_A^{-1}$ as $g\to0^+$. As expected, the limiting cutoff is on the order of the range of the Yukawa potential, $m_A^{-1}$.

At strong coupling ($g\gg1$), the repulsive Yukawa potential suppresses
the wavefunction out to progressively larger radii as $g$ increases.
The scattering length tracks this effective reflection radius. Since
the scattering length of the truncated repulsive core is bounded above
by $r_c$, matching the Yukawa result requires the cutoff itself to grow
with $g$,
\begin{equation}
m_A r_c \simeq m_A a_{\rm T}^{\rm Yuk}
\simeq \ln g-\ln\ln g+2\gamma_{\rm E}\,,
\qquad g\gg1\,.
\label{eq:rc-large-g}
\end{equation}

We use the same $r_c(g)$ in the attractive channel, since it marks the radius within which $|V_{\rm tree}|$ is strong regardless of sign. By construction, the piecewise model has the exact tree-level baseline and asymptotic tail; it differs from the full potential only in the short-distance loop profile ($r\lesssim r_c$) and the shape of the crossover, whose effects we test in Secs.~\ref{subsec:rep-full} and~\ref{subsec:att-full}.

\section{Elastic scattering in the repulsive channel}\label{sec:repulsive}
We first solve the piecewise potential~\eqref{eq:piecewise} in the repulsive
channel ($\chi\chi\to\chi\chi$, with $C_{\rm tree},C_{\rm loop}>0$). In the
zero-momentum limit the $s$-wave problem is exactly solvable, and we derive
the scattering length in closed form (details in Appendix~\ref{app:rep}). From
this result we identify the explicit condition under which the quantum force effect 
becomes non-perturbative and its contribution to the scattering dominates over
that of the tree-level Yukawa force. We
then include finite-velocity effects, which regulate the growth of the cross
section, and compare the analytical results with the numerical solution of the
full potential.

\subsection{Closed-form scattering length}\label{subsec:rep-closed}\label{subsec:rep-tail}

\begin{figure}[t]
\centering
\includegraphics[width=120mm]{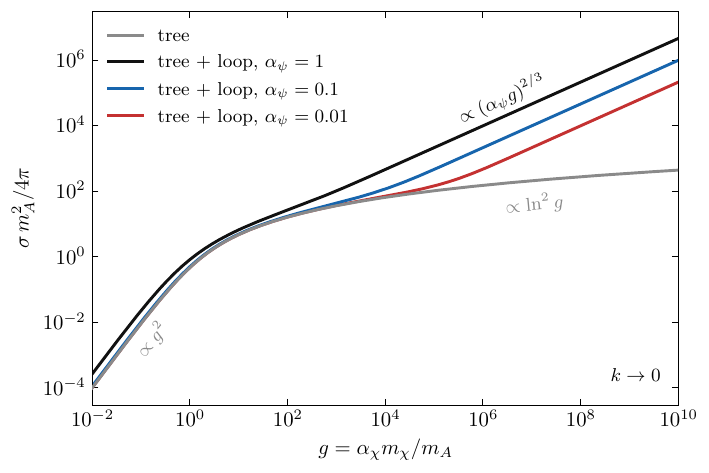}
\caption{Zero-energy repulsive cross sections with $r_c(g)$ fixed by Eq.~\eqref{eq:rc-match}. The grey curve shows the tree-level result from Eq.~\eqref{eq:rep-loopoff}. The other curves show the tree-plus-loop result from Eq.~\eqref{eq:aeff-rep-final} for $\alpha_\psi=0.01$, $0.1$,
and $1$.}
\label{fig:sec3-sigma}
\end{figure}

In each region of the piecewise potential, the zero-energy radial wavefunction is a linear combination of modified Bessel functions whose arguments at $r_c$ are the barrier actions $Z_{\rm tree}$ and $Z_{\rm loop}$ of Eq.~\eqref{eq:Z1Z2-def}. Matching at $r_c$ and imposing $u(r\to\infty)\to r-a$, we obtain the scattering length: 
\begin{align}
a_{\rm TL}
= a_{\rm tail}
\left[
1
+\frac{\sqrt{3}}{\pi}\,
\frac{
Z_{\rm tree}\,I_0(Z_{\rm tree})\,K_{1/3}(Z_{\rm loop})
-3Z_{\rm loop}\,I_1(Z_{\rm tree})\,K_{4/3}(Z_{\rm loop})
}{
3Z_{\rm loop}\,I_{-2/3}(Z_{\rm loop})\,I_1(Z_{\rm tree})
+Z_{\rm tree}\,I_{1/3}(Z_{\rm loop})\,I_2(Z_{\rm tree})
}
\right].
\label{eq:aeff-rep-final}
\end{align}
Here we have factored out the scattering length of the pure repulsive
$1/r^5$ potential, obtained by taking $r_c\to0$ at fixed $C_{\rm loop}$,
\begin{equation}
a_{\rm tail}
=\frac{2\pi\sqrt{3}}{3^{2/3}\,\Gamma(1/3)^2}
(2\mu C_{\rm loop})^{1/3}
= 0.955\; r_c\,Z_{\rm loop}^{2/3}\,.
\label{eq:atail}
\end{equation}
Turning off the loop ($Z_{\rm loop}\to0$) in Eq.~(\ref{eq:aeff-rep-final}) recovers the scattering length
of the truncated Coulomb core,
\begin{equation}
a_{\rm T}
=r_c\,\frac{I_2(Z_{\rm tree})}{I_0(Z_{\rm tree})}\,.
\label{eq:rep-loopoff}
\end{equation}
By Eq.~\eqref{eq:rc-match}, this reproduces the exact tree-level Yukawa
scattering length for every $g>0$. It approaches the Born result
$a_{\rm T}\simeq g/m_A$ at weak coupling and the hard-sphere result
$a_{\rm T}\simeq r_c\sim m_A^{-1}\ln g$ at strong coupling.

The resulting zero-energy cross sections for the truncated Coulomb core and the full piecewise potential, $\sigma=4\pi a^2$, are compared in
Fig.~\ref{fig:sec3-sigma}. At small $g$ both scale as $g^2$ and differ only at
$\mathcal{O}(\alpha_\psi)$. At large $g$ the tree-level cross section grows only as
$\ln^2 g$, while the tree-plus-loop cross section grows as the power law
$(\alpha_\psi g)^{2/3}$ and, for any fixed $\alpha_\psi>0$, eventually exceeds the
tree-level result by orders of magnitude. This is precisely the behavior expected from the estimate presented in the Introduction, see Eq.~\leqn{eq:parametric2}. In Sec.~\ref{sec:rep-limits}, we discuss when and how such a large enhancement of the loop contribution, relative to the tree-level one, can occur.

\begin{figure}[t]
\centering
\includegraphics[width=\textwidth]{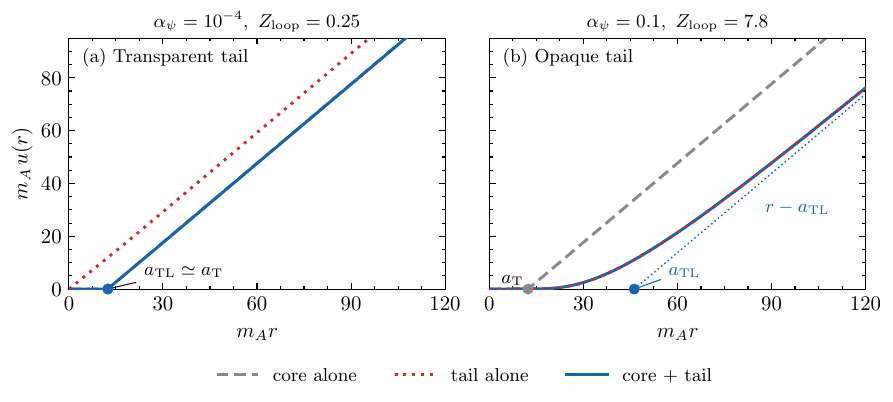}
\caption{Zero-energy radial wavefunctions of the piecewise potential for (a)~a transparent tail ($\alpha_\psi=10^{-4}$, $Z_{\rm loop}=0.25$) and (b)~an opaque tail ($\alpha_\psi=0.1$, $Z_{\rm loop}=7.8$) at fixed $g=10^6$ ($m_A r_c \approx 12$). Curves show the core alone (grey dashed), tail alone (red dotted), and core + tail (blue), with dots marking the scattering lengths. The opaque tail screens the core ($a_{\rm TL}\simeq a_{\rm tail}$), enhancing $\sigma\propto a^2$ by a factor of $\sim \mathcal{O}(10)$.}
\label{fig:sec3-mechanism}
\end{figure}

\subsection{From perturbative correction to loop dominance}\label{sec:rep-limits}

In this subsection, we show that the loop correction to the scattering length
grows from $\mathcal{O}(\alpha_\psi)$ to a factor that scales as a power of $g$, and identify where the transition occurs. Although $\alpha_\psi\ll1$
suppresses the loop potential by order $\epsilon=\alpha_\psi/(4\pi)$ at short distances, repeated mediator exchange, in particular in the tail beyond $r_c$ where the tree potential is negligible, produces non-perturbative effects. These are measured by the WKB actions $Z_{\rm tree}$ and $Z_{\rm loop}$, which grow as $\sqrt{g}$ [see Eq.~\eqref{eq:Z-UV}] and exceed unity for $m_\chi/m_A\gg1$. Expanding Eq.~\eqref{eq:aeff-rep-final} gives three regimes:
\begin{equation}
\frac{a_{\rm TL}}{a_{\rm T}} \simeq
\begin{cases}
1 + \dfrac{9Z_{\rm loop}^2}{Z_{\rm tree}^2}
= 1 + \dfrac{2\alpha_\psi}{\pi}\,,
& Z_{\rm tree},Z_{\rm loop}\ll1\,,
\\[10pt]
1 + \dfrac{3}{16}Z_{\rm loop}^2
= 1 + \dfrac{2\alpha_\psi}{3\pi}
\dfrac{g}{(m_A r_c)^3}\,,
& Z_{\rm tree}\gg1\gg Z_{\rm loop}\,,
\\[10pt]
0.96\,Z_{\rm loop}^{2/3}
\simeq \dfrac{(\alpha_\psi g)^{1/3}}{m_A r_c}\,,
& Z_{\rm tree},Z_{\rm loop}\gg1\,.
\end{cases}
\label{eq:rep-regimes}
\end{equation}

Semiclassically, penetration into a repulsive barrier at zero energy is controlled by the remaining WKB action,
\begin{equation}
A(r)\equiv\int_r^\infty{\rm d}r'\,\sqrt{2\mu V(r')}\,.
\label{eq:remaining-action}
\end{equation}
The wavefunction is strongly screened where $A(r)\gg1$ and approaches the free form $u\simeq r-a$ where $A(r)\ll1$, so $A(r_*)=1$ sets the effective reflection radius $r_*$ and hence the scattering length. For the $1/r^5$ tail, $A(r_c)=Z_{\rm loop}$ given by Eq.~\eqref{eq:Z-UV}, placing the transition from a transparent to an opaque tail at $Z_{\rm loop}\sim1$ (Fig.~\ref{fig:sec3-mechanism}).

\begin{figure}[t]
\centering
\includegraphics[width=120mm]{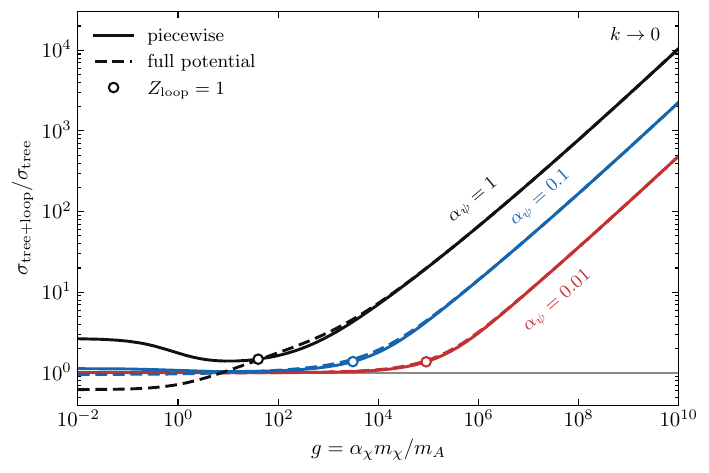}
\caption{Zero-energy repulsive cross section ratio $\sigma_{\rm tree+loop}/\sigma_{\rm tree}$ versus $g=\alpha_\chi m_\chi/m_A$ for $\alpha_\psi=0.01$, $0.1$, and $1$. Solid curves show the analytic results for the piecewise potential, dashed curves the numerical results for the full potential (Sec.~\ref{subsec:rep-full}), and open circles mark $Z_{\rm loop}=1$.}
\label{fig:sec3-ratio}
\label{fig:sec3-ratio-k0}
\end{figure}

Each regime in Eq.~\eqref{eq:rep-regimes} has a clear physical interpretation:
\begin{itemize}

\item \textbf{Weak coupling ($Z_{\rm tree},Z_{\rm loop}\ll1$)}:
For $g\ll1$ ($m_A r_c\simeq\sqrt2$), both barriers are transparent and Eq.~\eqref{eq:aeff-rep-final} reduces to the Born integral $a=2\mu\int_0^\infty{\rm d}r\,r^2V(r)$, giving a perturbative loop shift of order $Z_{\rm loop}^2/Z_{\rm tree}^2\sim\mathcal{O}(\alpha_\psi)$.

\item \textbf{Hard core, transparent tail ($Z_{\rm tree}\gg1\gg Z_{\rm loop}$):}
For $g\gg1$, the core saturates as a hard sphere of radius $a_{\rm T}\simeq r_c\sim m_A^{-1}\ln g$. Because the tail is still transparent, the wavefunction penetrates to $r_c$ and $a_{\rm TL}\simeq a_{\rm T}$ [Fig.~\ref{fig:sec3-mechanism}(a)]. Even so, since $a_{\rm T}$ grows only logarithmically with $g$, the relative tail correction $\sim Z_{\rm loop}^2\propto\alpha_\psi g/\ln^3g$ is enhanced by $g/\ln^3g$ over the naive $\alpha_\psi$ scaling.

\item \textbf{Tail dominance ($Z_{\rm tree},Z_{\rm loop}\gg1$):}
Once $Z_{\rm loop}\gg1$ ($\alpha_\psi g\gtrsim\ln^3g$), the repulsive tail becomes opaque and reflects the wavefunction at $r_*=r_cZ_{\rm loop}^{2/3}\gg r_c$ before it can reach the core [Fig.~\ref{fig:sec3-mechanism}(b)]. In Eq.~\eqref{eq:aeff-rep-final}, the core-dependent terms are exponentially screened as $K_\nu(Z_{\rm loop})/I_\nu(Z_{\rm loop})\sim\pi e^{-2Z_{\rm loop}}$, leaving $a_{\rm TL}\simeq a_{\rm tail}\simeq\,r_*$. The zero-energy cross section ratio then grows as a power law,
\begin{equation}
\frac{\sigma_{\rm tree+loop}}{\sigma_{\rm tree}}
=\left(\frac{a_{\rm TL}}{a_{\rm T}}\right)^2
\simeq\,Z_{\rm loop}^{4/3}
\simeq\frac{(\alpha_\psi g)^{2/3}}{(m_A r_c)^2}
\propto\frac{(\alpha_\psi g)^{2/3}}{\ln^2g}\,.
\label{eq:rep-ratio-asym}
\end{equation}
Because the power-law reflection radius $a_{\rm tail}\propto(\alpha_\psi g)^{1/3}$ outpaces the logarithmic Yukawa radius $a_{\rm T}\propto\ln g$, even a small coupling $\alpha_\psi\ll1$ yields $\sigma_{\rm tree+loop}\gg\sigma_{\rm tree}$ at large $g$.
\end{itemize}
Note that we do not consider $Z_{\rm loop} \gg 1 \gg Z_{\rm tree}$ as this is not possible in our model. 

Throughout the strong-core regime ($Z_{\rm tree}\gg1$), Eq.~\eqref{eq:aeff-rep-final} simplifies to
\begin{equation}
\frac{a_{\rm TL}}{a_{\rm T}}
\simeq
\frac{a_{\rm tail}}{r_c}\,
\frac{I_{-1/3}(Z_{\rm loop})}{I_{1/3}(Z_{\rm loop})}\,,
\label{eq:rep-hier}
\end{equation}
which depends solely on $Z_{\rm loop}$. Figure~\ref{fig:sec3-ratio} shows all three regimes for $\alpha_\psi=0.01$, $0.1$, and $1$: each curve starts on its Born plateau $(1+2\alpha_\psi/\pi)^2$ at $g\ll1$, dips toward unity near $g\sim10$ as the core hardens, and rises as a power law once $Z_{\rm loop}$ crosses unity (open circles), reaching orders-of-magnitude enhancement even for $\alpha_\psi=0.01$.

\subsection{Finite-velocity effects}\label{subsec:rep-velocity}

\begin{figure}[t]
\centering
\includegraphics[width=120mm]{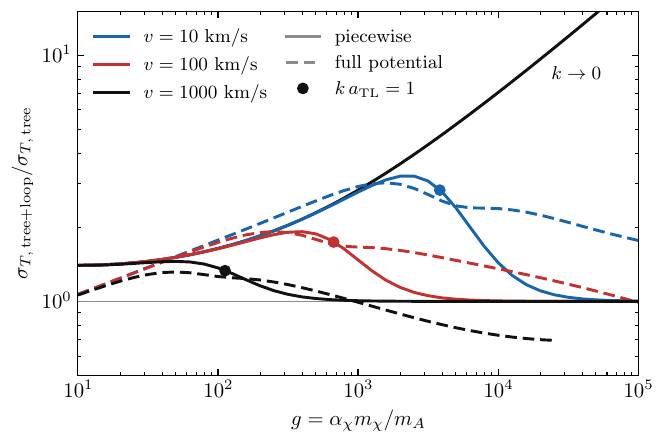}
\caption{Repulsive transfer cross section ratio at $v=10$, $100$, and $1000$~km/s for $\alpha_\chi=\alpha_\psi=1$. Solid curves show the piecewise $s$-wave closed form, dashed curves the full potential with all partial waves, and the black rising curve the $k\to0$ limit; filled circles mark $k\,a_{\rm TL}=1$. See Eq.~\leqn{eq:transfercross} for the definition of the transfer cross section.}
\label{fig:sec3-ratio-v}
\end{figure}

The analytic results described above apply at $k=0$. At finite relative momentum $k=\mu v$, the $s$-wave cross section~\eqref{eq:sigma_k} becomes 
\begin{equation}
\frac{\sigma_{\rm tree+loop}}{\sigma_{\rm tree}}=\frac{a_{\rm TL}^2}{a_{\rm T}^2}\,\frac{1+k^2a_{\rm T}^2}{1+k^2a_{\rm TL}^2}\,.
\label{eq:rep-ratio-k}
\end{equation}
For $k\,a_{\rm TL}\ll1$, the de~Broglie wavelength $1/k$ exceeds the barrier size and the ratio follows its zero-energy limit. Once $k\,a_{\rm TL}\gtrsim1$, both $\sigma_{\rm tree+loop}$ and $\sigma_{\rm tree}$ saturate at the $s$-wave unitarity bound $4\pi/k^2$; their ratio peaks just before $k\,a_{\rm TL}=1$ (see Fig.~\ref{fig:sec3-ratio-v}) and then returns toward unity.\footnote{Note that the expression~\leqn{eq:rep-ratio-k} is based on a perturbative expansion of the cross sections in powers of $ka$, and we expect that ${\cal O}(1)$ corrections to this expression will be generated at $ka\sim 1$. However, the qualitative unitarity-restoring behavior should remain intact.} 
Finite velocity, therefore, caps the non-perturbative enhancement: the ratio is largest at
\begin{equation} 
g_{\max}\sim \left(\frac{\alpha_\chi^3 }{\alpha_\psi v^3}\right)^{1/4}\label{eq:gmax}
\end{equation}
and decreases toward ${\cal O}(1)$ at sufficiently large $g$. Plugging Eq.~(\ref{eq:gmax}) into Eq.~(\ref{eq:rep-ratio-asym}), we obtain
\begin{equation}
    \frac{\sigma_{\rm tree+ loop}}{\sigma_{\rm tree}} \lesssim \frac{(\alpha_\chi\alpha_\psi/v)^{1/2}}{\ln^2 g}\,.
\end{equation}

A large loop enhancement thus requires three conditions: (i)~a strong core ($g\gg1$, so $a_{\rm T}\sim m_A^{-1}\ln g$); (ii)~an opaque tail ($Z_{\rm loop}\gtrsim1$); and (iii)~velocities low enough to resolve the tail ($k\,a_{\rm TL}\lesssim1$ or $g \lesssim g_{\max}$). At velocities relevant for DM scattering in galaxies and clusters ($v\sim10$--$1000$~km/s; Fig.~\ref{fig:sec3-ratio-v}), the loop enhancement is therefore smaller than the zero-velocity limit, Eq.~\leqn{eq:parametric2}. 
It nevertheless remains much
larger than the naive QFT expectation, ${\cal O}(\alpha_\psi/4\pi)$, so the
non-perturbative enhancement from the quantum force is still at work. For example, at $v=10$~km/s and $\alpha_\chi=\alpha_\psi=1$,
Fig.~\ref{fig:sec3-ratio-v} shows that $\sigma_{\rm tree+loop}/\sigma_{\rm tree}$
reaches $\sim3$, i.e., a relative loop correction of $\sim2$, about 20 times
larger than the naive estimate $\alpha_\psi/4\pi\sim0.1$.
For typical parameters, the loop
thus enhances the tree-level cross section by an order-one factor.

\subsection{Comparison with the full potential}\label{subsec:rep-full}

Comparing our analytic solution of the piecewise potential against the numerical solution of the full potential~\eqref{eq:Vfull} (see Figs.~\ref{fig:sec3-ratio} and~\ref{fig:sec3-ratio-v}) shows near-perfect agreement as we go deeper into the tail-dominated regime ($Z_{\rm loop}\gtrsim1$). In this regime, the wavefunction is excluded out to $r_*\simeq r_cZ_{\rm loop}^{2/3}\gg r_c$,
where both potentials reduce to the same $1/r^5$ tail. Therefore, the non-perturbative enhancement of the quantum force contribution to the cross section does \emph{not} depend on
the details of how the potential is modeled near $r_c$, which explains why the cross sections computed with the full and the piecewise potentials are in very good agreement.

The two models differ qualitatively only in the Born regime ($g\ll1$). Since the full loop potential is attractive at intermediate distances $0.5\lesssim m_Ar\lesssim4.8$ and $\int_0^\infty{\rm d}x\,x\,\mathcal F(x)=2$, it slightly reduces the Born cross section,
\begin{equation}
\frac{\sigma_{\rm tree+loop}}{\sigma_{\rm tree}}\bigg|_{\rm Born}=\left(1-\frac{2\alpha_\psi}{3\pi}\right)^2\,,
\label{eq:rep-born}
\end{equation}
whereas the purely repulsive piecewise model gives $(1+2\alpha_\psi/\pi)^2$; in both cases the shift is $\mathcal{O}(\alpha_\psi)$. 

For the full potential, we numerically compute the transfer cross section
\begin{align}
 \sigma_T \equiv\int {\rm d}\Omega \left(1- \cos \theta\right) \frac{{\rm d}\sigma}{{\rm d} \Omega} = \frac{4\pi}{k^2} \sum_{\ell =0}^\infty \left(\ell+1\right) \sin^2\left(\delta_{\ell+1}-\delta_\ell\right)\,,\label{eq:transfercross}
\end{align}
where ${\rm d}\sigma/{\rm d}\Omega$ is the differential cross section of DM elastic scattering, and $\delta_\ell$ is the phase shift of the $\ell$-th partial wave.
This is the quantity most relevant for SIDM phenomenology; see Sec.~\ref{sec:SIDM}. The numerical calculation includes all partial waves, following the procedure outlined in Ref.~\cite{Tulin:2013teo}. For each $\ell$, we numerically integrate the Schr\"odinger equation \eqref{eq:schrodinger} to extract the phase shift $\delta_\ell$. 
The sum is truncated at $\ell_{\rm max}$ (roughly $\sim k a$), which is determined by increasing $\ell$ until both the magnitude of the phase shift and 
the relative change in the partial sum of 
Eq.~\eqref{eq:transfercross} remain below $10^{-3}$ for twelve consecutive partial waves. Partial waves with $\ell\gg k r_0$, where $r_0$ is defined by $2\mu|V(r_0)|=k^2$, are held by the centrifugal barrier outside the region where the potential is strong, so they are perturbative even when the low partial waves are not. Their phase shifts are set by the $1/r^5$ tail, $\delta_\ell\simeq-2\mu C_{\rm loop}k^3/[3(\ell-1)\ell(\ell+1)(\ell+2)]\propto\ell^{-4}$ in the Born approximation, so the partial sums converge and the truncation error is negligible.

At finite velocity (Fig.~\ref{fig:sec3-ratio-v}), the $s$-wave closed form tracks the full all-partial-wave transfer cross section $\sigma_T$ up to the unitarity peak near $k\,a_{\rm TL}\simeq1$. For $k\,a_{\rm TL}\gsim 1$, higher partial waves enter and the agreement between the piecewise and full potential is only at a qualitative level. For the full potential, classical scattering is governed by the turning radius $2\mu V(r_t)=k^2$: at $v=10$~km/s, $r_t$ lies in the repulsive $1/r^5$ tail and the ratio stays above unity, whereas at $v=1000$~km/s, $r_t$ moves inward to $m_Ar_t\sim1$ where the full loop potential becomes attractive, dipping the ratio below unity. 

\section{Elastic scattering in the attractive channel}\label{sec:attractive}

We now turn to the attractive channel ($\chi\bar\chi\to\chi\bar\chi$, with $C_{\rm tree},C_{\rm loop}<0$). Replacing the modified Bessel functions of Sec.~\ref{sec:repulsive} with ordinary Bessel functions turns exponential screening into rapid oscillation inside the potential, producing $s$-wave resonances whenever a new bound state enters. Despite these resonances, the central physical result is the same as in the repulsive channel: once the loop tail becomes non-perturbative ($Z_{\rm loop}\gg1$), it sets the characteristic scattering scale and enhances the baseline cross section by the same power law, $(\alpha_\psi g)^{2/3}/\ln^2g$. We keep the definitions of $Z_{\rm tree}$, $Z_{\rm loop}$, and $r_c(g)$ unchanged, denote the repulsive counterparts of Sec.~\ref{sec:repulsive} with a superscript ``rep'', and defer derivations to Appendices~\ref{app:att}--\ref{app:att-avg}.

\subsection{Closed-form scattering length}\label{subsec:att-closed}

\begin{figure}[t]
\centering
\includegraphics[width=138.75mm]{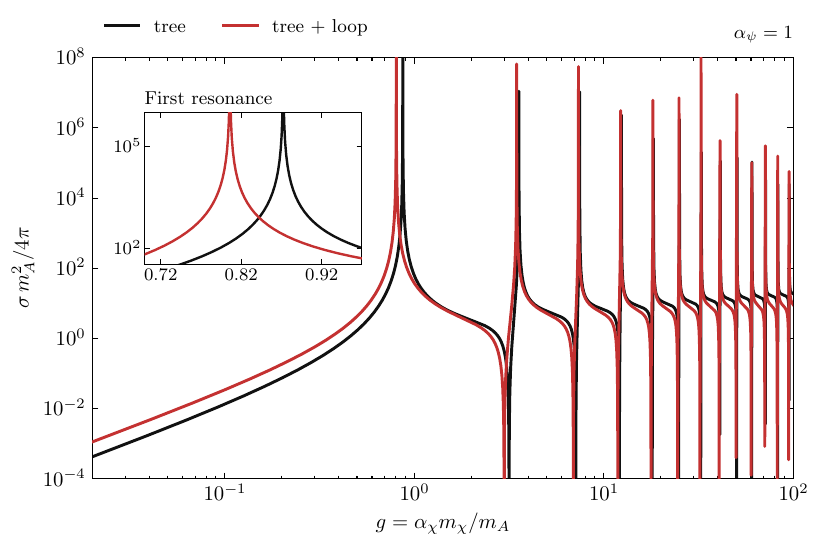}
\caption{Zero-energy attractive cross sections from Eqs.~\eqref{eq:aeff-att-final} and~\eqref{eq:att-loopoff}: tree only (black) and tree + loop (red) for $\alpha_\psi=1$, over $0.02\leq g\leq10^2$. The loop contribution shifts the resonance poles and the zeros between them. The inset shows the shift of the first resonance.}
\label{fig:sec4-sigma}
\end{figure}

As in Sec.~\ref{sec:repulsive}, we start by analyzing scattering in the piecewise potential for $\ell=0$ and $k=0$, where the wavefunctions can be found analytically. Matching the oscillatory inner and outer Bessel solutions at $r_c$ yields
\begin{align}
a_{\rm TL} = a_{\rm tail}\,
\frac{Z_{\rm tree}\,J_0(Z_{\rm tree})\,J_{-1/3}(Z_{\rm loop}) + 3Z_{\rm loop}\,J_1(Z_{\rm tree})\,J_{-4/3}(Z_{\rm loop})}
{Z_{\rm tree}\,J_0(Z_{\rm tree})\,J_{1/3}(Z_{\rm loop}) - 3Z_{\rm loop}\,J_1(Z_{\rm tree})\,J_{4/3}(Z_{\rm loop})}
\equiv a_{\rm tail}\,\frac{N_{\rm att}}{D_{\rm att}}\,,
\label{eq:aeff-att-final}
\end{align}
where the overall factor $a_{\rm tail}\simeq0.73\,(2\mu|C_{\rm loop}|)^{1/3}$ is identical to the repulsive tail scattering length in Eq.~\eqref{eq:atail}. Setting $Z_{\rm loop}\to0$ gives the tree-level counterpart of Eq.~\eqref{eq:rep-loopoff},
\begin{equation}
a_{\rm T} = -r_c\,\frac{J_2(Z_{\rm tree})}{J_0(Z_{\rm tree})}\,.
\label{eq:att-loopoff}
\end{equation}
In the Born limit ($g\ll1$), $a_{\rm TL}$ and $a_{\rm T}$ are simply the negatives of their repulsive counterparts, giving the same cross sections and $\mathcal{O}(\alpha_\psi)$ loop correction.

Beyond the Born regime, $a_{\rm TL}$ diverges whenever $D_{\rm att}=0$ (see Fig.~\ref{fig:sec4-sigma}). This divergence occurs when the energy of one of the bound states approaches zero from below, producing a resonance with the zero-energy scattering state. The resonant peaks in the scattering length are thus of the same origin, and occur for exactly the same parameters, as the peaks in the Sommerfeld factor previously discussed in Refs.~\cite{Ferrante:2025lbs,Bhattacharya:2026sfe}. We have verified numerically that each peak in $a_{\rm TL}$ corresponds to a shallow bound state.\footnote{We are grateful to Janna Goodman for the assistance with this numerical check.} In the interval between each pair of resonances, there is a single point where the scattering length vanishes ($N_{\rm att}=0$). Because the cross section at any single value of $g$ depends sensitively on the proximity of the nearest resonance, it is more instructive to consider a cross section averaged over a range of $g$ values covering a few full periods of the resonant comb. We find that for sufficiently large $g$, this average cross section shows exactly the same non-perturbative loop enhancement as in the repulsive channel; see Fig.~\ref{fig:sec4-sigma-typical}.

\subsection{Non-perturbative loop enhancement of the typical cross section}\label{subsec:att-phase}\label{subsec:att-typical}

\begin{figure}[t]
\centering
\includegraphics[width=\textwidth]{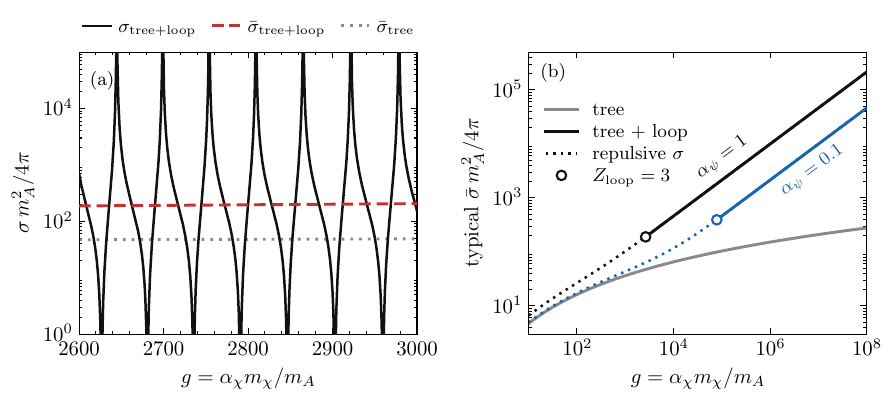}
\caption{Zero-energy attractive cross sections and their typical (phase-averaged) values, defined by $\bar\sigma\equiv\exp\langle\ln\sigma\rangle$. (a)~Linear zoom-in at $\alpha_\psi=1$ showing $\sigma_{\rm tree+loop}$ (black solid) oscillating across resonances around its typical level $\bar\sigma_{\rm tree+loop}=4\pi a_{\rm tail}^2$ (red dashed), well above the tree-only baseline $\bar\sigma_{\rm tree}=4\pi r_c^2$ (grey dotted). (b)~Typical cross sections $\bar\sigma$ as a function of $g$: tree only (grey) and tail-dominated tree + loop, $4\pi a_{\rm tail}^2$ (solid), for $\alpha_\psi=0.1$ and $1$, starting at the threshold for the first tail bound state ($Z_{\rm loop}=3$, open circles), compared with the repulsive cross sections of Fig.~\ref{fig:sec3-sigma} (dotted).}
\label{fig:sec4-sigma-typical}
\end{figure}

When the loop tail is non-perturbative ($Z_{\rm loop}\gg1$), expanding the outer Bessel functions in Eq.~\eqref{eq:aeff-att-final} factorizes the scattering length into an overall scale and an oscillatory phase factor (Appendix~\ref{app:att-phase}),
\begin{align}
a_{\rm TL}&\simeq a_{\rm tail}\,\frac{\cos\!\big(\Phi+\frac{\pi}{6}\big)}{\cos\!\big(\Phi-\frac{\pi}{6}\big)} \\
&= \frac{a_{\rm tail}}{2} \left( 1- \sqrt{3} \tan \left(\Phi-\frac{\pi}{6}\right) \right)
\,,
\qquad
\Phi\equiv Z_{\rm loop}-\frac{\pi}{4}+\theta_c\,,
\label{eq:att-phase}
\end{align}
where $\theta_c$ is the short-distance phase shift imparted by the core at $r_c$. The second equation has the Gribakin--Flambaum form for potentials with an attractive power-law tail with the mean scattering length $\overline{a} = a_{\rm tail}/2$ ~\cite{Gribakin:1993gf,Flambaum:1999zza}. All dependence on the core is isolated in the phase $\Phi$, which sweeps through one pole and one zero each time it advances by $\pi$, while the overall scale is fixed by the loop tail alone to $a_{\rm tail}\propto(\alpha_\psi g)^{1/3}$.

To extract the baseline cross section around which the resonances oscillate, we average logarithmically over the phase $\Phi$. Since $\langle\ln|\cos(\Phi+c)|\rangle_\Phi=-\ln2$ for any constant $c$,
\begin{equation}
\big\langle\ln|a_{\rm TL}|\big\rangle_\Phi=\ln a_{\rm tail}\,.
\label{eq:att-logavg}
\end{equation}
Defining the \emph{typical} cross section as the geometric mean over a resonance period $\bar\sigma\equiv\exp\langle\ln\sigma\rangle$, we obtain $\bar\sigma_{\rm tree+loop}=4\pi a_{\rm tail}^2$ [Fig.~\ref{fig:sec4-sigma-typical}(a)]. The same phase average of Eq.~\eqref{eq:att-loopoff} at $Z_{\rm tree}\gg1$ gives $\bar\sigma_{\rm tree}\simeq4\pi r_c^2$, so the typical cross section ratio in the tail-dominated regime is
\begin{equation}
\frac{\bar\sigma_{\rm tree+loop}}{\bar\sigma_{\rm tree}}
\simeq\left(\frac{a_{\rm tail}}{r_c}\right)^2
\simeq\,Z_{\rm loop}^{4/3}
\simeq\frac{(\alpha_\psi g)^{2/3}}{(m_Ar_c)^2}\,,
\qquad Z_{\rm loop}\gg1\,,
\label{eq:att-ratio-typ}
\end{equation}
which is identical to the repulsive enhancement in Eq.~\eqref{eq:rep-ratio-asym} [Fig.~\ref{fig:sec4-sigma-typical}(b)]. The physical origin is the same in both channels: $A(r_*)=1$ [Eq.~\eqref{eq:remaining-action}] defines the radius $r_*=r_c Z_{\rm loop}^{2/3}\propto(\alpha_\psi g)^{1/3}/m_A$ within which the $1/r^5$ tail dominates over the kinetic term. Whether the tail acts as an opaque barrier ($C_{\rm loop}>0$) or an oscillatory cavity ($C_{\rm loop}<0$), quantum reflection at $r\sim r_*$ sets the baseline scattering scale to $a_{\rm tail}\sim r_*\gg r_c$.

The only significant difference between the attractive $\bar{\sigma}$ and the repulsive $\sigma$ is the critical value of $g$ where the loop-dominated behavior sets in in each cross section. This can be understood as follows. 
In the repulsive channel the tail is a barrier: once it is opaque, $Z_{\rm loop}\gtrsim1$, the wave is reflected at $r_*>r_c$ and $a_{\rm TL}$ starts to grow from $r_c$ towards $a_{\rm tail}$. An attractive tail cannot reflect the wave in this way. When weak, it only speeds the wave up, so the wavefunction accumulates phase faster, its outer node moves inward, and the scattering length decreases.
The new scale $a_{\rm tail}$ appears only once the tail is deep enough to hold a bound state of its own. Behind a strong core, Eq.~\eqref{eq:att-hier-aeff} gives $a_{\rm TL}/a_{\rm T}\simeq(a_{\rm tail}/r_c)\,J_{-1/3}(Z_{\rm loop})/J_{1/3}(Z_{\rm loop})$.
This first diverges at $Z_{\rm loop}\approx 3$, indicating the appearance of the first tail bound state. Beyond this point the wavefunction oscillates inside the tail, 
and its average gives $|a_{\rm TL}|\sim a_{\rm tail}$. The attractive cross section $\bar{\sigma}$ therefore starts to rise at $Z_{\rm loop}\approx 3$ [open circles in Fig.~\ref{fig:sec4-sigma-typical}(b)], compared with $Z_{\rm loop}\sim1$ in the repulsive channel.

\subsection{Finite-velocity effects}\label{subsec:att-velocity}
\begin{figure}[t]
\centering
\includegraphics[width=112.5mm]{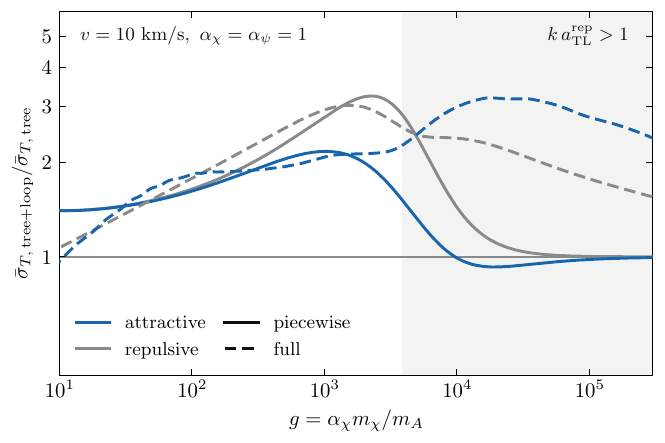}
\caption{Typical transfer cross section ratio $\bar\sigma_{T,\,\rm tree+loop}/\bar\sigma_{T,\,\rm tree}$ at $v=10$~km/s for $\alpha_\chi=\alpha_\psi=1$, comparing the $s$-wave closed forms~\eqref{eq:att-ratio-k} and~\eqref{eq:rep-ratio-k} (solid) against the full all-partial-wave solutions (dashed; attractive phase-averaged). Shading marks $k\,a^{\rm rep}_{\rm TL}>1$, where higher partial waves enter.}
\label{fig:sec4-ratio-v}
\end{figure}

\begin{figure}[t]
\centering
\includegraphics[width=112.5mm]{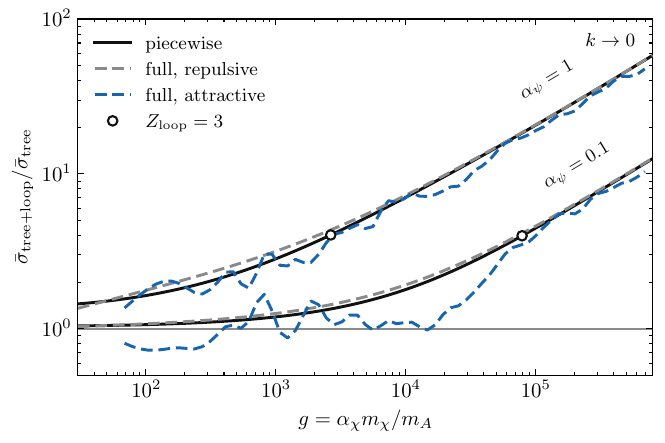}
\caption{Typical zero-energy cross section ratio $\bar\sigma_{\rm tree+loop}/\bar\sigma_{\rm tree}$ as a function of $g$ for $\alpha_\psi=0.1$ and $1$: piecewise closed form (black solid), full repulsive potential (grey dashed), and phase-averaged full attractive potential (blue dashed), with open circles marking $Z_{\rm loop}=3$.}
\label{fig:sec4-ratio-k0}
\end{figure}

At finite momentum $k=\mu v$, Eq.~\eqref{eq:sigma_k} caps each resonance at the unitarity bound $4\pi/k^2$. Averaging $\ln\sigma(k)$ over the phase $\Phi$ yields the typical finite-velocity cross section (Appendix~\ref{app:att-avg}),
\begin{equation}
\bar\sigma_{\rm tree+loop}(k)=\frac{4\pi a_{\rm tail}^2}{1+\sqrt3\,k\,a_{\rm tail}+k^2a_{\rm tail}^2}\,,\qquad Z_{\rm loop}\gg1\,.
\label{eq:att-typ-k}
\end{equation}
It reduces to $4\pi a_{\rm tail}^2$ at $k\to0$ and saturates at $4\pi/k^2$ for $k\,a_{\rm tail}\gg1$. Unlike the repulsive form $4\pi a_{\rm tail}^2/(1+k^2a_{\rm tail}^2)$, it decreases linearly at low velocity, $\bar\sigma_{\rm tree+loop}\simeq4\pi a_{\rm tail}^2\big(1-\sqrt3\,k\,a_{\rm tail}\big)$. However, this difference is at the order of $\mathcal{O}(k)$.

The tree-level cross section is itself a resonance comb and is averaged in the same way. In the piecewise model its resonances are narrow, with half-width $2r_c/Z_{\rm tree}$ in $a_{\rm T}$, so its linear term is suppressed by $1/Z_{\rm tree}$ and $\bar\sigma_{\rm tree}\simeq4\pi r_c^2/(1+k^2r_c^2)$, the repulsive form. Taking the ratio and extrapolating beyond $Z_{\rm loop}\gg1$ by replacing $a_{\rm tail}$ and $r_c$ with their repulsive counterparts $a^{\rm rep}_{\rm TL}$ and $a^{\rm rep}_{\rm T}$, gives at $\mathcal{O}(k^2)$:
\begin{equation}
\frac{\bar\sigma_{\rm tree+loop}}{\bar\sigma_{\rm tree}}
\simeq\left(\frac{a^{\rm rep}_{\rm TL}}{a^{\rm rep}_{\rm T}}\right)^2\,
\frac{1+\big(k\,a^{\rm rep}_{\rm T}\big)^2}{1+\sqrt3\,k\,a^{\rm rep}_{\rm TL}+\big(k\,a^{\rm rep}_{\rm TL}\big)^2}\,,
\label{eq:att-ratio-k}
\end{equation}
that is, Eq.~\eqref{eq:rep-ratio-k} modified by a factor of $(1+x^2)/(1+\sqrt3\,x+x^2)$ with $x=k\,a^{\rm rep}_{\rm TL}$. Compared with the comb-averaged full potential, Eq.~\eqref{eq:att-ratio-k} is accurate to about $10\%$ for $g\gtrsim30$ ($Z_{\rm loop}\gtrsim1$) and $k\,a^{\rm rep}_{\rm TL}\lesssim0.5$ (Fig.~\ref{fig:sec4-ratio-v}); at larger $k\,a^{\rm rep}_{\rm TL}$ higher partial waves take over.

This agreement rests on the phase average. In the full potential, the crossover from the tree to the tail is smooth, and a window in $g$ samples its single comb of broad resonances uniformly in $\Phi$. In the piecewise model, however, the core phase $\theta_c$ stays pinned near multiples of $\pi$ between narrow tree-level resonances, so an average over $g$ samples only the tree-level phase. The numerically comb-averaged piecewise cross section therefore retains the loop-induced structure of the discontinuous step at $r_c$, a zero at $Z_{\rm loop}\simeq1.87$ and a pole at $2.90$ (Appendix~\ref{app:att-phase}), and does not follow Eq.~\eqref{eq:att-ratio-k}. For this reason,  Eq.~\eqref{eq:att-ratio-k} is the uniform-phase typical value, which the full potential realizes.

As in Sec.~\ref{subsec:rep-velocity}, a large enhancement requires $g\gg1$, $Z_{\rm loop}\gtrsim3$, and $k\,a^{\rm rep}_{\rm TL}\lesssim1$, with unitarity moderating the typical enhancement to an $\mathcal{O}(1)$ factor at velocities relevant for astrophysical DM (Fig.~\ref{fig:sec4-ratio-v}).

\subsection{Comparison with the full potential}\label{subsec:att-full}

While the exact positions of individual resonances depend on the total WKB phase $\Phi$ accumulated across short distances ($r\lesssim r_c$), the non-perturbative enhancement of the typical cross section is governed by the asymptotic $1/r^5$ tail and is accurately captured by the piecewise model. To verify this, we solve the full attractive potential~\eqref{eq:Vfull} ($s=-1$) numerically and average $\ln\sigma$ over a sliding window in $\sqrt g$ spanning at least eight resonances.

In the full potential, the resonance combs straddle the corresponding repulsive cross sections: the logarithmic average of $|a_{\rm T}|$ agrees with the repulsive Yukawa scattering length to within $\sim10\%$ for $g\geq10^3$, and that of $|a_{\rm TL}|$ agrees with $a_{\rm TL}^{\rm rep}$ to within $\sim10\%$ for $Z_{\rm loop}\geq3$ (with $\sim5\%$ uncertainty attributable to the finite averaging window). Consequently, the ratio of the typical tree and tree+loop cross sections for the full attractive potential agrees with the same ratios computed with the full repulsive potential and the piecewise repulsive potential. The agreement (at the level of $25\%$ or better) persists across several orders of magnitude in $g$ above the threshold corresponding to $Z_{\rm loop}\simeq3$ (marked by open circles in Fig.~\ref{fig:sec4-ratio-k0}). For smaller $g$, the attractive and repulsive results diverge, due to the different physical pictures of the onset of the asymptotic behavior discussed above. At finite velocity ($v=10$~km/s; Fig.~\ref{fig:sec4-ratio-v}), Eq.~\eqref{eq:att-ratio-k} reproduces the full phase-averaged transfer cross section ratio to within $\sim 10\%$ for $k\,a^{\rm rep}_{\rm TL}<0.5$, capturing the unitarity-moderated peak of $\simeq 2$ before higher partial waves enter at $k\,a^{\rm rep}_{\rm TL}\gtrsim1$.

\section{Applications to dark matter self-interactions}
\label{sec:SIDM}
We now turn to phenomenology and apply the formalism developed above to
SIDM. We first take $\psi$ to be a generic light fermion and identify the
parameter space in which the self-interaction strength preferred by
observations is realized, focusing on how the non-perturbative effect of the
quantum force shifts this region. We then ask whether $\psi$ can be
identified with a Standard Model neutrino.

\subsection{SIDM from generic light fermion pairs}
\label{subsec:SIDM-generic}

We first treat $\psi$ as a generic light fermion in the dark sector. In this
case the couplings $\alpha_\chi$ and $\alpha_\psi$ are not directly constrained.
Cosmological bounds such as those from $N_{\rm eff}$ and the Lyman-$\alpha$
forest are easily evaded if the $\psi$ bath is sufficiently cold.

\begin{figure}[t]
\centering
\includegraphics[width=112.5mm]{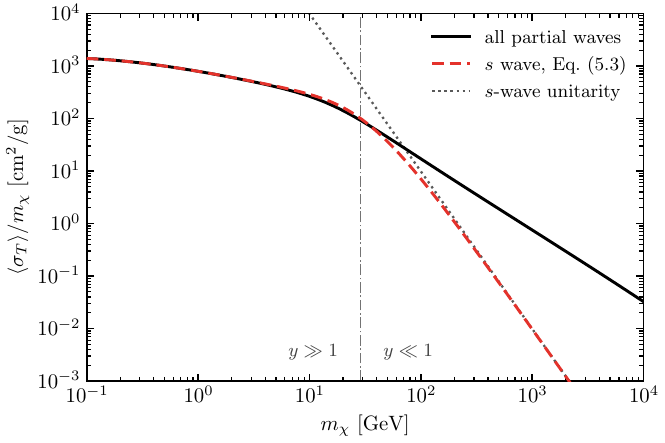}
\caption{Repulsive tree+loop $\langle\sigma_T\rangle/m_\chi$ at $m_A=10$~MeV and $\alpha_\chi=\alpha_\psi=1$: full partial-wave sum (solid) and $s$-wave result, Eq.~\eqref{eq:sigmaT-closed} (dashed); dotted: $s$-wave unitarity limit; dash-dotted: $y=1$.}
\label{fig:sidm-swave}
\end{figure}

In order to fully study the effect of DM self-interactions on structure formation, a numerical $N$-body simulation using the differential cross section needs to be performed. However, as a first approximation, 
the relevant physics can be captured by the velocity-averaged transfer cross section $\langle \sigma_T \rangle$ defined as~\cite{Tulin:2013teo}
\begin{align}
    \langle\sigma_T \rangle = \int \frac{{\rm d}^3 v}{(2 \pi v_0^2)^{3/2}}\,e^{-\frac{1}{2}v^2/v_0^2}\,\sigma_T(v)\,,
\end{align}
with $\sigma_T(v)$ defined in Eq.~\leqn{eq:transfercross}.
Here $v_0$ is the most probable DM velocity in a given astrophysical object. In the $s$-wave limit, the transfer cross section is simply given by
\begin{align}
    \sigma_T(v)
    &= \sigma(v)
     = \frac{4\pi}{1/a^2 + k^2}
     = \frac{4\pi a^2}{1+\mu^2 a^2 v^2}\,,
\end{align}
where $a$ is the zero-momentum scattering length. For the piecewise potential, $a$ can be computed analytically; in all other cases, it can be calculated numerically. (In the following plots, we use numerical results for the full potential.) 

For $\ell = 0$, we obtain
\begin{align}
    \langle \sigma_T \rangle_{\ell =0}
    &= \frac{4\pi a^2\,4\pi}{\left(2\pi v_0^2\right)^{3/2}}
       \int_0^\infty {\rm d}v\,
       \frac{v^2 e^{-v^2/(2v_0^2)}}{1+\mu^2 a^2 v^2}
    = \frac{4\pi}{\mu^2 v_0^2}
       \left[
       1-\sqrt{\pi}\,y\,e^{y^2}\operatorname{erfc}(y)
       \right],
\label{eq:sigmaT-closed}
\end{align}
where 
\begin{align}
    y &\equiv \frac{1}{\sqrt{2}\,|a|\,\mu v_0}\,,\qquad
    \operatorname{erfc}(y) \equiv \frac{2}{\sqrt{\pi}} \int_y^\infty {\rm d}t\,e^{-t^2}\,.
\end{align}
In limiting cases of large and small $y$ this expression simplifies as follows:
\begin{align}
\langle \sigma_T\rangle_{\ell = 0} \approx 
\begin{cases}
4\pi a^2 & \text{for $y \gg 1$}\;,\\[1em]
\dfrac{4\pi}{\mu^2 v_0^2} & \text{for $y \ll 1$}\;.
\end{cases}
\label{eq:sigmaT-limits}
\end{align}

\begin{figure}[t]
\centering
\includegraphics[width=\textwidth]{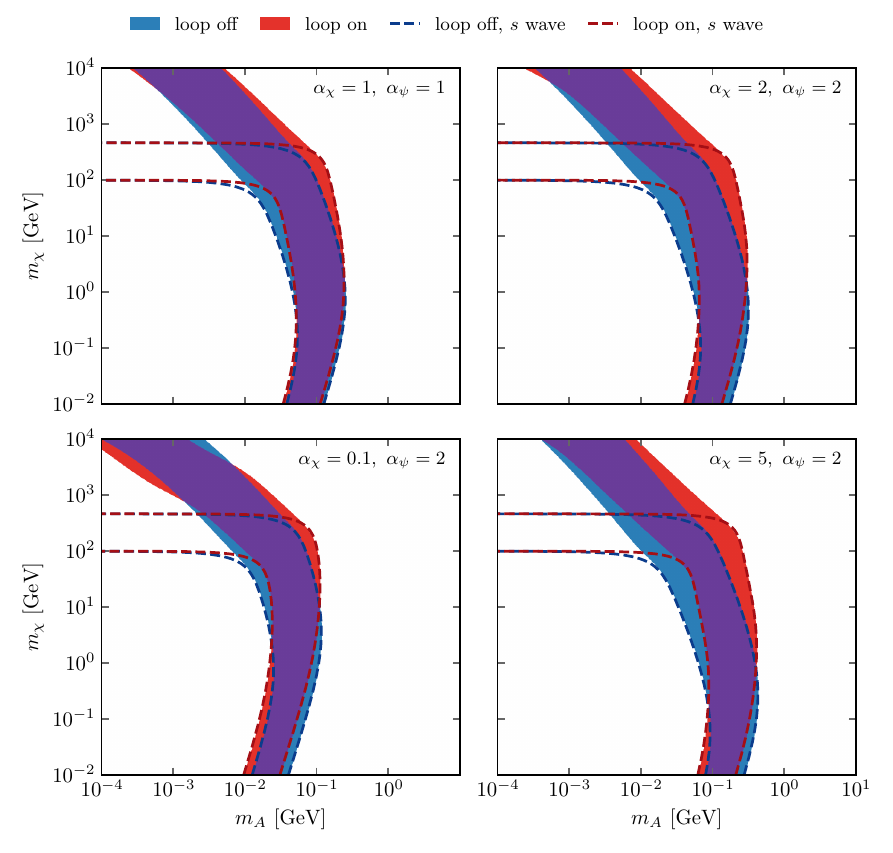}
\caption{SIDM-preferred region for the repulsive potential with $(\alpha_\chi,\alpha_\psi)=(1,1)$, $(2,2)$ (top) and $(0.1,2)$, $(5,2)$ (bottom). Filled regions include all partial waves; dashed lines show the $s$-wave result, Eq.~\eqref{eq:sigmaT-closed}. See text for details.
}
\label{fig:sidm-rep}
\end{figure}

\begin{figure}[t]
\centering
\includegraphics[width=\textwidth]{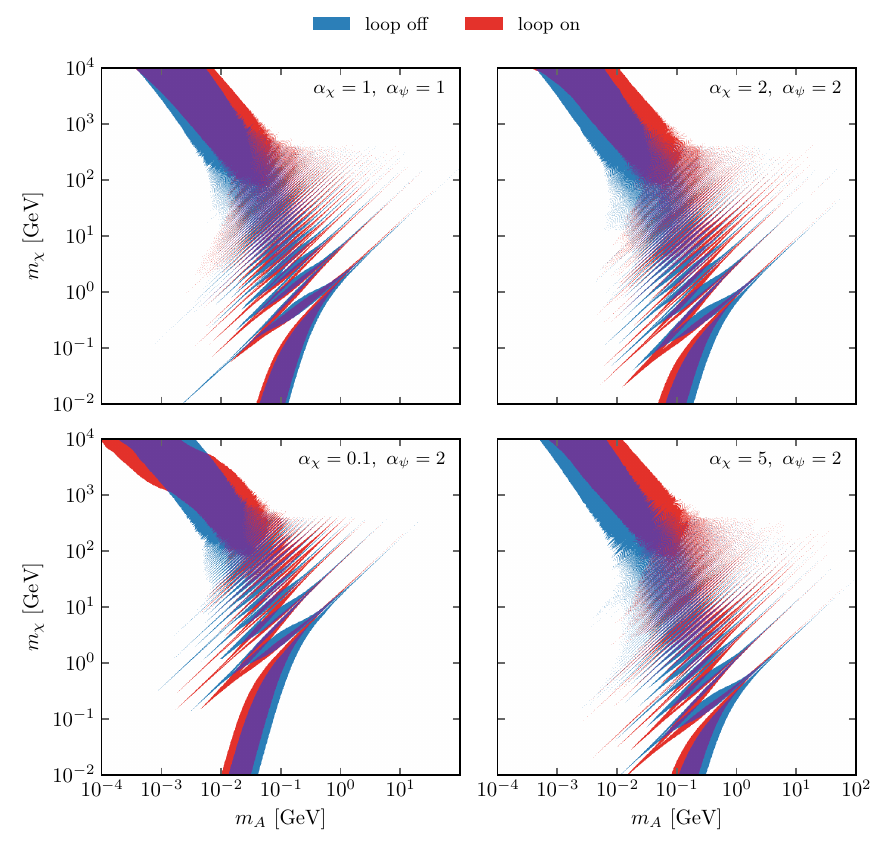}
\caption{Same as Fig.~\ref{fig:sidm-rep} for the attractive potential, without the $s$-wave lines. The diagonal fingers are resonances, which occur at fixed $g$ and hence along
$m_\chi\propto m_A$.}
\label{fig:sidm-att}
\end{figure}

The $s$-wave result is reliable only for $y\gg1$. For $y\lesssim1$, i.e.\ $\mu v_0|a|\gtrsim1$, the reduced de~Broglie wavelength is shorter than $|a|$, partial waves up to $\ell_{\rm max}\sim\mu v_0|a|$ contribute, and Eq.~\eqref{eq:sigmaT-closed} instead saturates at the $s$-wave unitarity limit, the second line of Eq.~\eqref{eq:sigmaT-limits}. Figure~\ref{fig:sidm-swave} compares it with the full partial-wave sum~\eqref{eq:transfercross} for the repulsive \text{tree$+$loop} potential at $m_A=10$~MeV and $\alpha_\chi=\alpha_\psi=1$. The two agree for $y\gg1$; already at $y\sim1$--3 the $s$-wave result is about 10\% high, and for $y\ll1$ it falls far below the full result, to about 1\% at $m_\chi=1$~TeV. The attractive channel behaves similarly: Eq.~\eqref{eq:sigmaT-closed} reproduces the resonances for $m_\chi\lesssim10$~GeV and fails beyond. An $s$-wave treatment would therefore end the SIDM-preferred regions at $m_\chi\approx460$~GeV [dashed lines in Fig.~\ref{fig:sidm-rep}], and we include all partial waves in what follows. Note, however, that $\ell_{\rm max}$ grows linearly with $\mu v$, so a direct evaluation of Eq.~\eqref{eq:transfercross} becomes impractical at high velocities. For $\mu v>2m_A$ ($10\,m_A$ in the attractive channel) we instead use its classical limit, $\sigma_T=2\pi\int_0^\infty{\rm d}b\,b\,[1-\cos\chi(b)]$, where $\chi(b)$ is the deflection angle of the classical trajectory with impact parameter $b=(\ell+\tfrac12)/k$, see Refs. ~\cite{Landau:1976mech,Goldstein:2002}. At the switching velocity, the classical and partial-wave results agree to within 0.1\% (repulsive) and 5\% (attractive).

Observations of dwarf galaxies and low-surface-brightness galaxies favor a self-interaction strength $\langle\sigma_T\rangle/m_\chi \sim 0.1$--$10~{\rm cm^2/g}$ at the relevant halo velocities~\cite{Tulin:2013teo}. Focusing on the dwarf galaxy scales, $v_0 \simeq 10~{\rm km/s}$, we map the region of the parameter space where $\langle\sigma_T\rangle/m_\chi$ predicted in our model falls within this window. The regions for the repulsive and attractive potentials are shown in
Figs.~\ref{fig:sidm-rep} and~\ref{fig:sidm-att}, respectively (we keep both
$\alpha_\chi$ and $\alpha_\psi$ below $4\pi$, the perturbative limit from
naive dimensional analysis). Here we use the full potential, Eqs.~\leqn{eq:Vfull}--\leqn{eq:Vloop}, and compute the wavefunction numerically, including all partial-wave  contributions. In each panel we compare the prediction obtained using the tree-level potential only (colored in blue) with that of the full potential (red); the overlap of the two predictions is shown in purple.
\begin{itemize}
    \item For the repulsive channel, the effect of the loop contribution is to shift the viable region, moving the band to heavier $m_A$ for a fixed $m_\chi$ as the cross section is enhanced (Sec.~\ref{sec:rep-limits}). As expected, the shift grows with both $\alpha_\psi$ and $\alpha_\chi$.
    \item For the attractive channel, the loop contribution introduces a new pattern of resonance peaks on top of the tree-level pattern, opening thin strips of viable parameter space that are absent when the loop is off. 
\end{itemize}
In both cases, a nominally loop-suppressed coupling shifts the SIDM-preferred parameter space appreciably, so the quantum force is phenomenologically relevant for DM self-interactions even in the regime where the underlying QFT is perturbative. This is a direct consequence of the non-perturbative enhancement of the loop contribution to non-relativistic scattering, discussed earlier in this paper.

\subsection{SIDM from the neutrino force}
\label{subsec:SIDM-neutrino-force}

We now ask whether $\psi$ can be identified with the SM neutrinos. The
simplest option, in which $A$ is identified with the Standard Model $Z$, does not work: away from resonances, SIDM requires
$m_A\lesssim1$~GeV (Figs.~\ref{fig:sidm-rep} and~\ref{fig:sidm-att}), even for
$\alpha_\chi$ well above electroweak size. We therefore take $A$ to be a new
light vector with a generic coupling to left-handed neutrinos:
\begin{equation}
  \mathcal{L}\supset A_\mu\sum_{i,j}g_\nu^{ij}\,\bar\nu_i\gamma^\mu P_{\rm L}\nu_j\,,
  \qquad \alpha_\nu^{ij}\equiv\frac{|g_\nu^{ij}|^2}{4\pi}\,,
  \label{eq:Lnu}
\end{equation}
where $P_{\rm L}\equiv(1-\gamma^5)/2$, $i,j$ label the neutrino flavors, and
$g_\nu^{ij}=(g_\nu^{ji})^*$. We make no assumption about the UV completion above
the electroweak scale. Since both $A$ vertices of the neutrino loop lie on the
same fermion line, the long-range potential is set by
$\alpha_\psi=\frac12\sum_{i,j}\alpha_\nu^{ij}$, where the factor $1/2$ reflects
the chirality of the neutrinos.

A model-independent bound on the same combination of couplings follows from invisible $Z$
decays. Away from resonances, SIDM requires
$m_A\lesssim{\rm GeV}\ll m_Z$ (see Figs.~\ref{fig:sidm-rep}
and~\ref{fig:sidm-att}), which modifies the invisible width of the $Z$ through
its emission from, and exchange between, the final-state neutrinos. Because
the $Z$ couples universally to the neutrino flavors, the current to which $A$
couples is conserved in $Z\to\nu\bar\nu$. Hence the UV divergences cancel by the
Ward identity, and the double logarithms $\ln^2(m_Z/m_A)$ of real emission,
$Z\to\nu\bar\nu A$, cancel against those of the virtual vertex correction in the
measured inclusive width, since $A$ is invisible. For $m_A\ll m_Z$ this leaves
the QED-like correction
\begin{equation}
  N_\nu=3+\frac{3}{4\pi}\sum_{i,j}\alpha_\nu^{ij}\,.
  \label{eq:Nnu}
\end{equation}
If other new-physics shifts to the electroweak observables entering
the LEP extraction are negligible, the measured $N_\nu=2.9963\pm0.0074$~\cite{ALEPH:2005ab,Janot:2019oyi} then
requires, at 95\%~CL,
\begin{equation}
  \alpha_\psi=\frac12\sum_{i,j}\alpha_\nu^{ij}\lesssim0.02\,,
  \label{eq:nu-bound}
\end{equation}
for any flavor structure of the couplings. This bound is conservative. For
$m_A\lesssim\mathcal{O}(100)$~MeV, meson decays and cosmology can be more
constraining, depending on the flavor structure~\cite{Laha:2013xua,Berryman:2022hds},
and couplings to charged leptons, usually required by gauge invariance, lead to
much stronger bounds~\cite{Altmannshofer:2014pba,NA64:2024klw,BaBar:2016sci}.
We nevertheless adopt Eq.~\eqref{eq:nu-bound} as the most generic bound in the
following. A mediator heavier than the $Z$ evades this constraint but can then provide the
SIDM cross section only near resonances (Fig.~\ref{fig:sidm-att}), where the
loop can shift the tree-level resonance positions by up to
$\mathcal{O}(10\%)$.

For $\alpha_\psi\lesssim0.02$ and at dwarf-galaxy velocities, non-perturbative enhancement of the loop contribution to the elastic scattering cross section does not occur. The loop enhancement factor stops
growing with $g$ at $g_*\propto\alpha_\chi/v$, where unitarity takes over
(Sec.~\ref{subsec:rep-velocity}), and up to that point, the contribution of the loop potential is a small
perturbation on the non-perturbative tree-level core, corresponding to the regime $Z_{\rm tree}\gg 1\gg Z_{\rm loop}$. To first order in
$\alpha_\psi$, expanding around the zero-energy tree solution
$u\simeq r-a_{\rm T}$ outside the core gives
$\delta a=\int_{a_{\rm T}}^\infty {\rm d}r\,2\mu V_{\rm loop}(r)(r-a_{\rm T})^2
=2\mu C_5/(12a_{\rm T}^2)$, or
\begin{equation}
  \frac{\sigma_{\rm tree+loop}}{\sigma_{\rm tree}}-1
  \simeq\frac{4}{3\pi}\,\frac{\alpha_\psi\,g}{(m_Aa_{\rm T})^3}\,,
  \label{eq:nu-DWBA}
\end{equation}
in agreement with the second line of Eq.~\ref{eq:rep-regimes}, where $a_{\rm T} \simeq r_c$. This exceeds the naive estimate $\alpha_\psi/4\pi$ by a factor
$(16/3)\,g/(m_Aa_{\rm T})^3\gg1$: the core suppresses the tree-level cross
section far below its Born value, while the tail outside it is not suppressed.
Solving the full potential with all partial waves at $v=10$~km/s and
$\alpha_\psi=0.02$, we find a maximal repulsive enhancement of $5\%$ for
$\alpha_\chi=1$ and $20\%$ when the microscopic perturbative bound is saturated, $\alpha_\chi=4\pi$.\footnote{At
$\alpha_\chi\simeq4\pi$, perturbation theory in $\alpha_\chi$ breaks down:
corrections not captured by the potential, such as vertex corrections and
crossed diagrams, are of relative size $\alpha_\chi/4\pi\sim1$, so this value
is only indicative.} The SM neutrino force therefore changes the DM
self-interaction cross section in dwarf galaxies by at most
$\mathcal{O}(10\%)$.\footnote{If
neutrinos are Dirac, $\psi$ can instead be the right-handed neutrinos, coupled
to a gauge-singlet mediator. The bound on $\alpha_\psi$ then does not apply
and the loop effects can be much bigger, as shown in Sec.~\ref{subsec:SIDM-generic}.} This is generally too small to have a significant effect on SIDM phenomenology. Nevertheless, this is still roughly two orders of magnitude above the
naive loop-factor estimate, $\alpha_\psi/4\pi\lesssim 10^{-3}$.

\paragraph{Comparison with previous literature.}
We close this section with a comment on
Refs.~\cite{Orlofsky:2021mmy,Wang:2026cyl}, which also studied the effect of
the SM neutrino force on SIDM.

Ref.~\cite{Orlofsky:2021mmy} considered asymmetric DM, with neutrino-pair exchange as the only
force between DM particles, and with $\chi$ coupled to a neutrino and a heavier
scalar $\phi$ through $y\,\bar\nu\chi\phi$. This ``$s$-channel'' UV completion differs from the ``$t$-channel''
one in Sec.~\ref{subsec:uv}, but at large distances the potential again takes
the form of Eq.~\eqref{eq:tail}, $V=C_5/r^5$, with
$C_5=|y|^4/(128\pi^3m_\Delta^4)$ and $m_\Delta^2\equiv m_\phi^2-m_\chi^2$.
Ref.~\cite{Orlofsky:2021mmy} then used the scattering length of a pure
repulsive $1/r^5$ potential, $a=0.73\,(2\mu C_5)^{1/3}$, which gives
$\sigma\propto|y|^{8/3}$. This result is non-perturbative, and according to our analysis above, it assumes that the
tail expels the wavefunction from $r\lesssim(2\mu C_5)^{1/3}$, so it holds only
if that region lies where the $1/r^5$ form is valid. In this model, however,
the $1/r^5$ form holds only for $r\gg r_5\equiv m_\chi/m_\Delta^2$ and becomes less singular at shorter distances~\cite{Xu:2021daf}. The
tail action from $r_5$ outward is [cf.~Eq.~\eqref{eq:Z1Z2-def}]
\begin{equation}
  Z_{\rm loop}=\frac23\left(\frac{2\mu C_5}{r_5^3}\right)^{1/2}
  \simeq0.01\,|y|^2\,\frac{m_\Delta}{m_\chi}\,.
\end{equation}
For the benchmark
$m_\phi=1.1\,m_\chi$ used in Ref.~\cite{Orlofsky:2021mmy}, this gives
$Z_{\rm loop}\simeq5\times10^{-3}|y|^2\ll1$ for any perturbative coupling $|y|\lesssim 1$.\footnote{For $m_\phi\gtrsim\sqrt2\,m_\chi$, $r_5$ falls below the DM Compton wavelength $1/m_\chi$, where the non-relativistic potential is no longer defined,
and the action should be evaluated from $r\sim1/m_\chi$ instead, giving
$Z_{\rm loop}\simeq0.01\,|y|^2(m_\chi/m_\Delta)^2$. Hence
$Z_{\rm loop}\lesssim0.01\,|y|^2$ for any $m_\phi>m_\chi$.}
The scattering is
therefore deep in the Born regime, with $\sigma\propto|y|^8$, many orders of
magnitude below the cross section of Ref.~\cite{Orlofsky:2021mmy}. After taking into account the correct scaling behavior of the cross section,
we find that, for the UV model considered in Ref.~\cite{Orlofsky:2021mmy},
neutrino-pair exchange alone cannot provide the self-interaction required for
SIDM.\footnote{The same $s$-channel model was studied numerically in
Ref.~\cite{Wang:2026cyl} for symmetric DM, i.e., $\chi\bar\chi$ scattering with
an attractive potential, with the coupling fixed by the relic abundance; that
analysis finds $\sigma_T/m_\chi\lesssim10^{-12}~{\rm cm^2/g}$.}

Ref.~\cite{Wang:2026cyl} also solved numerically the full potential of the
$t$-channel model, a scalar version of the UV model in Sec.~\ref{subsec:uv},
where the neutrino loop corrects the tree-level Yukawa potential.
Once the bounds on the neutrino
coupling are imposed, the authors found that the self-scattering in the viable SIDM
parameter space is dominated by tree-level exchange, and that the loop matters
only near resonances or for couplings above these bounds. Although the mediator studied in~\cite{Wang:2026cyl} is a scalar and the potential is attractive, this conclusion agrees qualitatively with our results, and our analysis provides an analytical
understanding of it. The loop becomes non-perturbative only once the tail is strong at
the edge of the tree-level core, $\alpha_\psi g\gtrsim(m_Aa_{\rm T})^3$, and at
finite velocity its effect is capped by unitarity, so the maximal enhancement
is set by $\alpha_\chi\alpha_\psi/v$. For couplings allowed by the neutrino
bounds, this combination is too small to change the tree-level cross section by orders of magnitude, though it is much larger than the naive
loop-factor estimate, as shown by Eq.~(\ref{eq:nu-DWBA}).

\section{Conclusions}
\label{sec:conclusions}

Theories of the dark sector may contain new long-range forces between dark matter particles. The existence of such forces is motivated by data on small-scale structures such as dwarf galaxies, where they would naturally lead to the observationally preferred Self-Interacting Dark Matter (SIDM) scenario. Many authors considered long-range DM forces arising from a tree-level exchange of a mediator particle, such as a dark photon. Quantum (loop) corrections to the tree-level exchange have been generally omitted in these studies, based on the assumption that such corrections are negligible as long as the underlying quantum field theory is in the perturbative regime.

In this paper, we show that this assumption does not always hold. We identify the conditions under which the effects of the loop diagrams on the non-relativistic elastic scattering cross section, relevant for SIDM, are amplified well beyond the level expected from the perturbative QFT. The reason for this is simple. Non-relativistic scattering is described by a quantum-mechanical potential, to which tree- and loop-level QFT diagrams each contribute a term. Each term in the potential can be roughly characterized by two parameters: its overall strength, and its range. The overall strength is determined by the QFT couplings, and is always weaker for the loop term compared to the tree one, as long as the underlying QFT is perturbative. In contrast, the range is determined by the  {\it masses} of the particles being exchanged. The effect highlighted in this paper occurs when the range of the loop term is much larger than that of the tree term; this happens whenever light particles may be exchanged in the loop which cannot participate in tree-level elastic scattering (for example due to their spin). Outside the Born approximation, the large range of the loop potential can parametrically enhance its contribution to the scattering amplitude. This enhancement can compensate for the weaker overall strength of the loop potential, so that the scattering cross section may in fact be dominantly determined by the loop term. 

We have analyzed the non-perturbative enhancement of the loop contribution to
elastic scattering in detail for both repulsive and attractive DM potentials,
within a QFT-based, UV-complete model of DM self-interactions. In our model, a massive vector boson coupled to DM mediates a tree-level Yukawa potential. The same vector mediator also couples to a light fermion, whose pair exchange produces a $1/r^5$ tail in the DM interaction potential. Our analysis uses an
approximate piecewise potential which allows for a closed-form solution to the
quantum-mechanical scattering problem, yielding analytic understanding of the
physics. In the repulsive channel, once the tail is strong at the edge of the
tree-level core, the scattering length grows as a power of
$g\equiv\alpha_\chi m_\chi/m_A$, while the tree-level one grows only
logarithmically. The cross section ratio then scales as
$(\alpha_\psi g)^{2/3}/\ln^2g$, which can be parametrically large even for
small microscopic couplings $\alpha_{\chi,\psi}$.
In the attractive channel, the tail
adds its own family of resonances, and the cross section averaged over them
shows the same enhancement.
We have also performed a numerical study using the exact potential, computed
directly from QFT. This serves to confirm our analytic intuition, as well as
allows us to extend the analysis to cases (e.g.\ finite velocity and higher-$\ell$
modes) where analytic solution cannot be found. At finite velocity the enhancement is limited by unitarity.
Finally, we have quantified the effect of the non-perturbative loop
enhancement on SIDM phenomenology in the context of dwarf galaxies. We find that, even with perturbative microscopic couplings, the loop
can enhance the cross section by an $\mathcal{O}(1)$ factor at dwarf-galaxy
velocities, which can shift the
SIDM-preferred region of parameter space appreciably and, in the attractive
channel, open new resonant regions. If the light fermion is a Standard Model
neutrino, however, the invisible $Z$ width limits $\alpha_\psi\lesssim0.02$,
and the neutrino force changes the cross section in dwarf galaxies by at most
$\mathcal{O}(10\%)$. This is still well above the naive loop-factor estimate.

Several directions remain open. The mechanism relies only on a power-law tail (with either sign)
that falls faster than $1/r^2$, so it applies to quantum forces from light particles of other spins and Lorentz structures~\cite{Fichet:2017bng,Banks:2020gpu}, including spin-dependent potentials, and to non-integer power laws from hidden conformal sectors~\cite{Brax:2019koq,Chaffey:2021tmj} (see also Refs.~\cite{Csaki:2021gfm,Hong:2022gzo} for DM from such sectors). These cases deserve a dedicated study. Quantum forces are also modified in a background of the light
particles, such as the cosmic neutrino background~\cite{Horowitz:1993kw, Ferrer:1998ju,Ferrer:1999ad, Ghosh:2022nzo,Blas:2022ovz,Ghosh:2024qai,Ittisamai:2025oxf} or an ultralight DM
field~\cite{VanTilburg:2024xib,Barbosa:2024pkl,Grossman:2025cov,Cheng:2025fak,Gan:2025nlu,Ferrante:2025lbs,Cheng:2025ern,Bouley:2026frx,Yin:2026rfe,Gan:2026pkx},
where they can become stronger and develop a longer range. It would be interesting to
study whether such background-induced forces can provide a new source of DM
self-interactions. 
Finally, while unitarity limits the enhancement of DM self-interactions at
dwarf-galaxy velocities, the cap loosens at lower velocities. The
non-perturbative effect of quantum forces can therefore be much more
significant for DM annihilation in colder environments, such as the smallest
DM halos and the early Universe. The formalism developed here applies directly
to this case (Appendix~\ref{app:sommerfeld}).

\section*{Acknowledgement}
The authors thank Philip Tanedo, Zuowei Liu, Rashmish Mishra, Gopolang Mohlabeng, Tracy Slatyer, and Yue Zhang for useful conversations. We are grateful to Janna Goodman for the assistance in the numerical evaluation of bound state spectra. This work was supported by the NSF grants PHY-2309456 and PHY-2609553. S.F. acknowledges support from the Eric and Wendy Schmidt AI in Science Postdoctoral Fellowship, a program of Schmidt Sciences. B.Y. thanks the Hangzhou Institute for Advanced Study
for its warm hospitality during a visit in which part of this work was completed.

\appendix

\section{Classical versus quantum forces}
\label{app:quantumVSclassical}
To better distinguish the classical and quantum origins of the two potentials, we explicitly restore $\hbar$ and $c$ in Eqs.~(\ref{eq:Vtree}) and (\ref{eq:Vloop}). We obtain
\begin{align}
V_{\rm tree}(r) &= \frac{\alpha_\chi \hbar c}{ r} e^{- x}    \,, \label{eq:Vtreeapp}\\
V_{\rm loop}(r) & = -\frac{\alpha_\chi \alpha_\psi\hbar c}{3\pi r}\left[e^{x}\left(2+x\right){\rm Ei}(-x)+e^{-x}\left(2-x\right){\rm Ei}(x)+2\right],\label{eq:Vloopapp} 
\end{align}
where $x \equiv m_A r c/\hbar$ and  $\alpha_{\chi,\psi}\equiv g_{\chi,\psi}^2/(4\pi)$.

At first sight, one might conclude that both potentials vanish in the classical limit by taking $\hbar\to0$ while keeping $\alpha_\chi$ and $m_A$ fixed. However, this cannot be the correct classical limit, since $V_{\rm tree}$ can also be derived entirely within classical field theory and therefore must survive as $\hbar\to0$. The reason is that neither $\alpha_\chi$ nor $m_A$ is itself a classical observable. A familiar example is the Coulomb potential (in Gaussian units),
$V_{\rm Coulomb} = e^2/r = \alpha \hbar c /r$, where the quantity measurable in classical electrostatics is the electric charge $e\equiv\sqrt{\alpha\hbar c}$, not the fine-structure constant $\alpha$. 

Similarly, the parameters with classical meaning here are the effective charge $Q_\chi\equiv\sqrt{\alpha_\chi\hbar c}$ and the inverse Compton wavelength $\mu_A\equiv m_A c/\hbar$, rather than the microscopic parameters $\alpha_\chi$ and $m_A$.  Indeed, the classical Proca Lagrangian (in Gaussian units),\footnote{The Yukawa potential (\ref{eq:Vtreeapp}) follows from the static solution of the Proca equation,
$\partial_\mu F^{\mu\nu}+\mu_A^2A^\nu
=4\pi J_\chi^\nu/c$,
where
$F_{\mu\nu}\equiv\partial_\mu A_\nu-\partial_\nu A_\mu$
and
$J_\chi^\mu\equiv cQ_\chi\bar\chi\gamma^\mu\chi$
is the classical source current.}
\begin{align}
{\mathscr L}_{\rm cl}
=
-\frac{1}{16\pi}F_{\mu\nu}F^{\mu\nu}
+\frac{1}{8\pi}\mu_A^2A_\mu A^\mu
-\frac{1}{c}A_\mu J_\chi^\mu\,,
\end{align}
contains no explicit dependence on $\hbar$ and is fully specified by the two classically measurable quantities $Q_\chi$ and $\mu_A$. The appropriate classical limit of Eq.~(\ref{eq:Vtreeapp}) is therefore 
\begin{align}
\hbar\to0 \,,
\qquad
Q_\chi,\ \mu_A\ {\rm fixed}\,, \label{eq:classicallimit1}   
\end{align}
which yields
\begin{align}
V_{\rm tree}(r)
=
\frac{Q_\chi^2}{r}e^{-\mu_A r}\;.
\label{eq:Vtreeapp2}
\end{align}
As expected, the Yukawa potential remains finite in this limit, confirming its classical origin.

We now turn to the loop-level potential (\ref{eq:Vloopapp}). To identify the classical parameter of the loop, note that $\psi$ couples to
$\chi$ at long wavelengths, $k\ll\mu_A$, through a contact interaction of
strength
\begin{equation}
G_{\rm eff}\equiv\frac{g_\chi g_\psi}{\mu_A^2}
=\frac{4\pi\sqrt{\alpha_\chi\alpha_\psi}}{\mu_A^2}\,,
\end{equation}
which is measured by the leading Born cross section of a $\psi$ wave of wavenumber $k$
scattering off a static $\chi$, $\sigma_{\psi\chi}=G_{\rm eff}^2k^2/(2\pi)$.
Both $\sigma_{\psi\chi}$ and $k$ are wave quantities, defined without
reference to $\hbar$, so $G_{\rm eff}$ plays the same role for $\psi$ that the
polarizability plays for an atom probed by classical light. Fixing the cross section at a given wavenumber fixes the magnitude of $G_{\rm eff}$ at this order.
In terms of
$G_{\rm eff}$, the long-range potential reads
\begin{equation}
V_{\rm loop}(x\gg1)=\frac{G_{\rm eff}^2\,\hbar c}{2\pi^3r^5}\,,\label{eq:VloopGeff}
\end{equation}
the analog of the Casimir--Polder potential~\cite{Casimir:1947kzi}
$V_{\rm CP}=-23\,\hbar c\,\alpha_1\alpha_2/(4\pi r^7)$ between two
polarizable atoms, where $\alpha_i$ is the polarizability of each atom. Like the latter, it is proportional to $\hbar$ at fixed
classical parameters, reflecting its origin in vacuum fluctuations of the
$\psi$ field.

Alternatively, Eq.~\eqref{eq:VloopGeff} can be derived in a source-field
picture, analogous to the derivation of the Yukawa potential from the Proca
Lagrangian, although the resulting force is intrinsically quantum rather than
classical~\cite{Grossman:2025jub}. At distances $r\gg\mu_A^{-1}$ (and hence $r\gg\mu_\chi^{-1}$, since
$m_\chi\gg m_A$ in the regime of interest), we treat the $\chi$ particles as a
prescribed number current $n_\chi^\mu\equiv\bar\chi\gamma^\mu\chi$. Restoring $\hbar$ and $c$, the
Lagrangian density of the massless fermion is
\begin{equation}
  \mathcal L_\psi=\hbar c\left(
    \bar\psi\,i\gamma^\mu\partial_\mu\psi
    -G_{\rm eff}\,n_\chi^\mu\,\bar\psi\gamma_\mu\psi
  \right).
\end{equation}
Fixing $G_{\rm eff}$ and the source profile keeps the Dirac operator fixed.
Unlike the Proca equation, however, the resulting equation of motion for
$\psi$ is homogeneous: the source does not generate a classical $\psi$ field,
but polarizes the $\psi$ vacuum, inducing a current
$\Delta\langle\bar\psi\gamma^\mu\psi\rangle$ whose static component scales as
$\Delta\langle\bar\psi\gamma^0\psi\rangle\sim G_{\rm eff}/r^5$ at leading
order in $G_{\rm eff}$. A test particle $\chi$ at distance $r$ then feels the potential
$V_{\rm loop}\sim\hbar c\,G_{\rm eff}\,\Delta\langle\bar\psi\gamma^0\psi\rangle
\sim\hbar c\,G_{\rm eff}^2/r^5$, in agreement with
Eq.~\eqref{eq:VloopGeff}.

The proper classical limit of Eq.~(\ref{eq:Vloopapp}) is therefore
\begin{align}
\hbar\to 0\,,
\qquad
G_{\rm eff},\ \mu_A\ {\rm fixed}\;.\label{eq:classicallimit2}
\end{align}
Rewriting Eq.~(\ref{eq:Vloopapp}) in terms of $G_{\rm eff}$ and $\mu_A$ yields
\begin{align}
V_{\rm loop}(r) =
-\frac{\mu_A^4G_{\rm eff}^2 \hbar c}
{48\pi^3r}
\left[
e^{\mu_A r}(2+\mu_A r)\,{\rm Ei}(-\mu_A r)
+
e^{-\mu_A r}(2-\mu_A r)\,{\rm Ei}(\mu_A r)
+2
\right].
\label{eq:Vloopapp2}
\end{align}
Unlike $V_{\rm tree}$, the potential in Eq.~(\ref{eq:Vloopapp2}) vanishes linearly as $\hbar \to 0$, confirming its genuinely quantum origin.

\section{Repulsive channel: scattering length and Sommerfeld factor}\label{app:rep}

We derive the zero-energy $s$-wave scattering length~\eqref{eq:aeff-rep-final} and Sommerfeld factor for the repulsive piecewise potential~\eqref{eq:piecewise}.

\subsection{Scattering length}

For $C_{\rm tree},C_{\rm loop}>0$, the substitution~\eqref{eq:substitutions} gives a modified Bessel equation on each side of $r_c$. Regularity at the origin leaves one inner mode, while the outer solution contains both independent modes,
\begin{align}
u_{\rm in}(r) &= A_{\rm in}\sqrt{r}\,I_1(\xi_{\rm in})\,, \label{eq:u-in-rep}\\
u_{\rm out}(r) &= \xi_{\rm out}^{-1/3}\big[A_{\rm out}\,I_{1/3}(\xi_{\rm out}) + B_{\rm out}\,K_{1/3}(\xi_{\rm out})\big]\,, \label{eq:u-out-rep}
\end{align}
where
\begin{equation}
\xi_{\rm in}=2\sqrt{2\mu C_{\rm tree}\,r}\,,\qquad
\xi_{\rm out}=\beta\,r^{-3/2}\,,\qquad
\beta\equiv\frac{2}{3}\sqrt{2\mu C_{\rm loop}}\,,
\end{equation}
so that $\xi_{\rm in}(r_c)=Z_{\rm tree}$ and $\xi_{\rm out}(r_c)=Z_{\rm loop}$.

At large $r$, the small-argument expansions of the outer modes give
\begin{align}
\xi_{\rm out}^{-1/3}I_{1/3}(\xi_{\rm out}) &\simeq \frac{3}{2^{1/3}\,\Gamma(1/3)}\,,\notag\\[2pt]
\xi_{\rm out}^{-1/3}K_{1/3}(\xi_{\rm out}) &\simeq \frac{\Gamma(1/3)}{(2\beta)^{2/3}}\,r - \frac{3\,\Gamma(2/3)}{2^{4/3}}\,.
\end{align}
Requiring asymptotic normalization~\eqref{eq:free-wave} fixes $B_{\rm out}=(2\beta)^{2/3}/\Gamma(1/3)$ and the scattering length $a_{\rm TL}$. Using $\Gamma(1/3)\Gamma(2/3)=2\pi/\sqrt{3}$, we can write
\begin{equation}
a_{\rm TL} = a_{\rm tail}\left(1 - \frac{\sqrt{3}}{\pi}\,p\right), \qquad p \equiv \frac{A_{\rm out}}{B_{\rm out}}.
\label{eq:aeff-p}
\end{equation}
Here, $a_{\rm tail}$ is the pure-tail scattering length in Eq.~\eqref{eq:atail}. In the limit $r_c\to0$ at fixed $C_{\rm loop}$, regularity at the origin excludes the exponentially growing $I_{1/3}$ mode, so $p=0$ and $a_{\rm TL}=a_{\rm tail}$.

At finite $r_c$, the continuity of $u$ and $u'$ determines $p$. One simple way to impose this is through the logarithmic derivative, 
\begin{align}
    \zeta \equiv r_c \frac{u_{\rm in}'(r_c)}{u_{\rm in}(r_c)} = r_c \frac{u_{\rm out}'(r_c)}{u_{\rm out}(r_c)} .
\end{align}
Using the following identities,
\begin{align}
\frac{{\rm d}}{{\rm d}\xi}\big[\xi\,I_1(\xi)\big] &= \xi\,I_0(\xi)\,,\notag\\[2pt]
\frac{{\rm d}}{{\rm d}\xi}\big[\xi^{-1/3}I_{1/3}(\xi)\big] &= \xi^{-1/3}I_{4/3}(\xi)\,,\notag\\[2pt]
\frac{{\rm d}}{{\rm d}\xi}\big[\xi^{-1/3}K_{1/3}(\xi)\big] &= -\xi^{-1/3}K_{4/3}(\xi)\,,
\end{align}
we obtain
\begin{equation}
\frac{Z_{\rm tree}}{2}\,\frac{I_0(Z_{\rm tree})}{I_1(Z_{\rm tree})}
= \frac{3Z_{\rm loop}}{2}\,\frac{K_{4/3}(Z_{\rm loop}) - p\,I_{4/3}(Z_{\rm loop})}{K_{1/3}(Z_{\rm loop}) + p\,I_{1/3}(Z_{\rm loop})}\,.
\label{eq:match-rep}
\end{equation}
Solving Eq.~\eqref{eq:match-rep} gives $p=-N_{\rm rep}/D_{\rm rep}$, with
\begin{align}
N_{\rm rep} &\equiv Z_{\rm tree}\,I_0(Z_{\rm tree})\,K_{1/3}(Z_{\rm loop}) - 3Z_{\rm loop}\,I_1(Z_{\rm tree})\,K_{4/3}(Z_{\rm loop})\,, \label{eq:p-rep}\\
D_{\rm rep} &\equiv Z_{\rm tree}\,I_0(Z_{\rm tree})\,I_{1/3}(Z_{\rm loop}) + 3Z_{\rm loop}\,I_1(Z_{\rm tree})\,I_{4/3}(Z_{\rm loop})\,. \label{eq:D-rep}
\end{align}
Substituting $p$ into Eq.~\eqref{eq:aeff-p} gives $a_{\rm TL}=a_{\rm tail}\big[1+(\sqrt{3}/\pi)N_{\rm rep}/D_{\rm rep}\big]$. Rewriting $D_{\rm rep}$ with the Bessel recurrences
\begin{equation}
I_{-2/3}(z)=I_{4/3}(z)+\frac{2}{3z}\,I_{1/3}(z)\,,\qquad
I_2(z)=I_0(z)-\frac{2}{z}\,I_1(z)\;,
\end{equation}
reproduces Eq.~\eqref{eq:aeff-rep-final}.

Taking $Z_{\rm loop}\to0$ in Eq.~\eqref{eq:aeff-rep-final} recovers the truncated-core result~\eqref{eq:rep-loopoff}. For $Z_{\rm tree}\gg1$, the approximations $I_0\simeq I_1\simeq I_2$ and the identity $K_{1/3}=\pi\,(I_{-1/3}-I_{1/3})/\sqrt{3}$ give Eq.~\eqref{eq:rep-hier}. In the core-free limit $Z_{\rm tree}\to0$ at fixed $r_c$, the inner solution is proportional to $r$. Equation~\eqref{eq:match-rep} then gives $p=K_{2/3}(Z_{\rm loop})/I_{-2/3}(Z_{\rm loop})$ and the scattering length of the tail truncated at $r_c$ [Fig.~\ref{fig:sec3-mechanism}],
\begin{equation}
a_{\rm TL} \to a_{\rm tail}\left[1 - \frac{\sqrt{3}}{\pi}\,\frac{K_{2/3}(Z_{\rm loop})}{I_{-2/3}(Z_{\rm loop})}\right].
\label{eq:rep-treeoff}
\end{equation}

\subsection{Sommerfeld factor}
\label{app:sommerfeld1}
The Sommerfeld factor~\eqref{eq:sommerfeld_def} follows from the slope at the origin of the asymptotically normalized solution. Since $I_1(\xi_{\rm in})\simeq\xi_{\rm in}/2$ near the origin, $R(0)=u_{\rm in}'(0)=A_{\rm in}\sqrt{2\mu C_{\rm tree}}$. With $R_{\rm free}(0)=1$, this gives
\begin{equation}
S = 2\mu C_{\rm tree}\,A_{\rm in}^2 = \frac{Z_{\rm tree}^2}{4r_c}\,A_{\rm in}^2\,.
\label{eq:S-Ain}
\end{equation}
To evaluate $u_{\rm out}(r_c)$, we use $p=-N_{\rm rep}/D_{\rm rep}$ and the Wronskian identity
\begin{equation}
I_{1/3}(z)\,K_{4/3}(z)+I_{4/3}(z)\,K_{1/3}(z)=\frac{1}{z}\,.
\end{equation}
This gives
\begin{align}
u_{\rm out}(r_c) &= B_{\rm out}\,Z_{\rm loop}^{-1/3}\big[p\,I_{1/3}(Z_{\rm loop}) + K_{1/3}(Z_{\rm loop})\big]\notag\\[2pt]
&= \frac{3 B_{\rm out}\,I_1(Z_{\rm tree})}{Z_{\rm loop}^{1/3}\,D_{\rm rep}}\,.
\label{eq:Ain}
\end{align}
Continuity with $u_{\rm in}(r_c)=A_{\rm in}\sqrt{r_c}\,I_1(Z_{\rm tree})$ fixes $A_{\rm in}$. Substituting into Eq.~\eqref{eq:S-Ain} and using $B_{\rm out}=(2\beta)^{2/3}/\Gamma(1/3)$ and $\beta=Z_{\rm loop}r_c^{3/2}$ gives
\begin{equation}
S = \frac{9\,Z_{\rm tree}^2\,Z_{\rm loop}^{2/3}}{2^{2/3}\,\Gamma(1/3)^2\,D_{\rm rep}^2}\,.
\label{eq:S-rep-final}
\end{equation}
Both $a_{\rm TL}$ and $S$ are controlled by $D_{\rm rep}$, which is strictly positive for $C_{\rm tree},C_{\rm loop}>0$, so neither has poles in the repulsive channel. In the weak-coupling limit ($Z_{\rm tree},Z_{\rm loop}\ll1$),
\begin{equation}
D_{\rm rep}\simeq Z_{\rm tree}\,I_{1/3}(Z_{\rm loop})\simeq \frac{3\,Z_{\rm tree}}{\Gamma(1/3)}\left(\frac{Z_{\rm loop}}{2}\right)^{1/3},
\end{equation}
so $S\to1$. Direct numerical integration of Eq.~\eqref{eq:schrodinger} reproduces Eqs.~\eqref{eq:aeff-rep-final} and~\eqref{eq:S-rep-final} to better than $10^{-7}$ at the points we tested.

\section{Attractive channel: scattering length and Sommerfeld factor}\label{app:att}

For $C_{\rm tree},C_{\rm loop}<0$, the substitution~\eqref{eq:substitutions} gives ordinary Bessel equations instead of the modified ones. The regular inner solution and the two outer modes are
\begin{align}
u_{\rm in}(r) &= A_{\rm in}\sqrt{r}\,J_1(\xi_{\rm in})\,, \label{eq:u-in-att}\\
u_{\rm out}(r) &= \xi_{\rm out}^{-1/3}\big[A_{\rm out}\,J_{1/3}(\xi_{\rm out}) + B_{\rm out}\,J_{-1/3}(\xi_{\rm out})\big]\,, \label{eq:u-out-att}
\end{align}
where
\begin{equation}
\xi_{\rm in}=2\sqrt{2\mu|C_{\rm tree}|\,r}\,,\qquad
\xi_{\rm out}=\beta\,r^{-3/2}\,,\qquad
\beta\equiv\frac{2}{3}\sqrt{2\mu|C_{\rm loop}|}\,.
\end{equation}
If the attractive $1/r^5$ tail is extended to the origin, both outer modes oscillate as $\xi_{\rm out}\to\infty$ and vanish there as $r^{5/4}$, so regularity leaves their relative phase undetermined. This is the familiar ``fall to the center'' of attractive potentials more singular than $1/r^2$~\cite{Landau:1991wop,Frank:1971xx}. The tail alone therefore does not define the problem: it needs a short-distance completion in which the potential is less singular than $1/r^2$. Here the completion is the Coulomb-like tree-level potential at $r\lesssim 1/m_A$ (Sec.~\ref{subsec:uv}). In the piecewise picture, the matching to the inner solution at $r_c$ fixes the phase. 

\subsection{Scattering length}

The two outer modes have distinct leading behavior as $r\to\infty$,
\begin{align}
\xi_{\rm out}^{-1/3}J_{1/3}(\xi_{\rm out}) &\simeq \frac{3}{2^{1/3}\,\Gamma(1/3)}\,,\notag\\[2pt]
\xi_{\rm out}^{-1/3}J_{-1/3}(\xi_{\rm out}) &\simeq \frac{2^{1/3}}{\Gamma(2/3)\,\beta^{2/3}}\,r\,.
\end{align}
As in Appendix~\ref{app:rep}, by matching to the asymptotic form of the free scattering wave (Eq.~\eqref{eq:free-wave}), we can read off $B_{\rm out}=\Gamma(2/3)\,\beta^{2/3}/2^{1/3}$ and $a_{\rm TL}$. Using $\Gamma(1/3)\,\Gamma(2/3)=2\pi/\sqrt{3}$, we can write
\begin{equation}
a_{\rm TL} = -a_{\rm tail}\,p\,, \qquad p \equiv \frac{A_{\rm out}}{B_{\rm out}}\,,
\label{eq:aeff-att-p}
\end{equation}
where $a_{\rm tail}$ is given by Eq.~\eqref{eq:atail} with $C_{\rm loop}\to|C_{\rm loop}|$. The tail sets this overall scale, and the core affects $a_{\rm TL}$ through $p$. Using the following identities
\begin{equation}
\frac{{\rm d}}{{\rm d}\xi}\big[\xi\,J_1(\xi)\big] = \xi\,J_0(\xi)\,,\qquad
\frac{{\rm d}}{{\rm d}\xi}\big[\xi^{-1/3}J_{\pm 1/3}(\xi)\big] = \mp\,\xi^{-1/3}J_{\pm 4/3}(\xi)\,,
\end{equation}
we match the logarithmic derivatives at $r_c$ to obtain
\begin{equation}
\frac{Z_{\rm tree}}{2}\,\frac{J_0(Z_{\rm tree})}{J_1(Z_{\rm tree})}
= \frac{3Z_{\rm loop}}{2}\,\frac{p\,J_{4/3}(Z_{\rm loop}) - J_{-4/3}(Z_{\rm loop})}{p\,J_{1/3}(Z_{\rm loop}) + J_{-1/3}(Z_{\rm loop})}\,.
\label{eq:match-att}
\end{equation}
Where $u(r_c)=0$ (e.g., at zeros of $J_1(Z_{\rm tree})$), both sides of Eq.~\eqref{eq:match-att} diverge; the condition is then to be read with the denominators multiplied out, i.e., as the vanishing of the Wronskian of $u_{\rm in}$ and $u_{\rm out}$ at $r_c$, which is linear in $p$ and finite for all $Z_{\rm tree}$ and $Z_{\rm loop}$. Solving Eq.~\eqref{eq:match-att} gives $p=-N_{\rm att}/D_{\rm att}$, with $N_{\rm att}$ and $D_{\rm att}$ defined in Eq.~\eqref{eq:aeff-att-final}. Substituting into Eq.~\eqref{eq:aeff-att-p} then gives the scattering length in Eq.~\eqref{eq:aeff-att-final}.

Taking $Z_{\rm loop}\to0$ in Eq.~\eqref{eq:aeff-att-final} and using the recurrences
\begin{equation}
J_2(z)=\frac{2}{z}\,J_1(z)-J_0(z)\,,\qquad
J_{-4/3}(z)=-\frac{2}{3z}\,J_{-1/3}(z)-J_{2/3}(z)
\end{equation}
recovers the truncated-core scattering length~\eqref{eq:att-loopoff}. In the core-free limit $Z_{\rm tree}\to0$ at fixed $r_c$, the inner solution is proportional to $r$. The matching condition then gives $p=J_{2/3}(Z_{\rm loop})/J_{-2/3}(Z_{\rm loop})$ and the attractive counterpart of Eq.~\eqref{eq:rep-treeoff},
\begin{equation}
a_{\rm TL} \to -a_{\rm tail}\,\frac{J_{2/3}(Z_{\rm loop})}{J_{-2/3}(Z_{\rm loop})}\,,
\label{eq:att-treeoff}
\end{equation}
The resonances occur at the zeros of $J_{-2/3}$. The first lies at $Z_{\rm loop}\approx1.24$, and the $n$-th approaches $(n-7/12)\pi$ at large $n$. When the core is strong and its phase is pinned, the tail resonances instead approach the zeros of $J_{1/3}$ (Appendix~\ref{app:att-phase}).

\subsection{Sommerfeld factor}
\label{app:sommerfeld2}
With the normalization of Appendix~\ref{app:rep}, the slope $u_{\rm in}'(0)=A_{\rm in}\sqrt{2\mu|C_{\rm tree}|}$ gives $S=Z_{\rm tree}^2 A_{\rm in}^2/(4r_c)$. To evaluate $u_{\rm out}(r_c)$, we use $p=-N_{\rm att}/D_{\rm att}$ and the Wronskian identity
\begin{equation}
J_{4/3}(z)\,J_{-1/3}(z) + J_{-4/3}(z)\,J_{1/3}(z) = -\frac{\sqrt{3}}{\pi z}\,.
\end{equation}
This gives
\begin{align}
u_{\rm out}(r_c) &= B_{\rm out}\,Z_{\rm loop}^{-1/3}\big[p\,J_{1/3}(Z_{\rm loop}) + J_{-1/3}(Z_{\rm loop})\big]\notag\\[2pt]
&= \frac{3\sqrt{3}\,B_{\rm out}\,J_1(Z_{\rm tree})}{\pi\,Z_{\rm loop}^{1/3}\,D_{\rm att}}\,.
\end{align}
Again, continuity fixes $A_{\rm in}$. Using $B_{\rm out}=\Gamma(2/3)\,\beta^{2/3}/2^{1/3}$, $\beta=Z_{\rm loop}r_c^{3/2}$, and $\Gamma(1/3)\Gamma(2/3)=2\pi/\sqrt{3}$, we obtain
\begin{equation}
S = \frac{9\,Z_{\rm tree}^2\,Z_{\rm loop}^{2/3}}{2^{2/3}\,\Gamma(1/3)^2\,D_{\rm att}^2}\,,
\label{eq:S-att-final}
\end{equation}
The zeros of $D_{\rm att}$ give exactly the same set of poles in $a_{\rm TL}$ and $S$. Each pole occurs when a bound state crosses the zero-energy threshold (Sec.~\ref{subsec:att-closed}). Direct numerical integration of Eq.~\eqref{eq:schrodinger} reproduces Eqs.~\eqref{eq:aeff-att-final} and~\eqref{eq:S-att-final} to better than $10^{-7}$ at the points we tested.

\section{Attractive channel: phase form and resonances}\label{app:att-phase}

For $Z_{\rm loop}\gg1$, the outer Bessel functions in Eq.~\eqref{eq:aeff-att-final} can be expanded using
\begin{equation}
J_\nu(z) \simeq \sqrt{\frac{2}{\pi z}}\,\cos\!\Big(z - \frac{\nu\pi}{2} - \frac{\pi}{4}\Big)\,.
\end{equation}
At leading order, the numerator and denominator share a factor $\sqrt{2/(\pi Z_{\rm loop})}$, leaving
\begin{align}
N_{\rm att}&\propto Z_{\rm tree}\,J_0(Z_{\rm tree})\cos\!\Big(Z_{\rm loop}-\frac{\pi}{12}\Big)-3Z_{\rm loop}\,J_1(Z_{\rm tree})\sin\!\Big(Z_{\rm loop}-\frac{\pi}{12}\Big)\,,\notag\\[2pt]
D_{\rm att}&\propto Z_{\rm tree}\,J_0(Z_{\rm tree})\cos\!\Big(Z_{\rm loop}-\frac{5\pi}{12}\Big)-3Z_{\rm loop}\,J_1(Z_{\rm tree})\sin\!\Big(Z_{\rm loop}-\frac{5\pi}{12}\Big)\,.
\end{align}
Writing the core coefficients in polar form,
\begin{equation}
Z_{\rm tree}\,J_0(Z_{\rm tree}) \equiv \rho\cos\theta_c\,, \qquad
3Z_{\rm loop}\,J_1(Z_{\rm tree}) \equiv \rho\sin\theta_c\,, \qquad \rho>0\,,
\end{equation}
reduces their ratio to
\begin{equation}
\frac{N_{\rm att}}{D_{\rm att}}\simeq\frac{\cos\!\big(Z_{\rm loop}-\frac{\pi}{12}+\theta_c\big)}{\cos\!\big(Z_{\rm loop}-\frac{5\pi}{12}+\theta_c\big)}\,,
\end{equation}
Defining $\Phi\equiv Z_{\rm loop}-\pi/4+\theta_c$ gives Eq.~\eqref{eq:att-phase}.

Each advance of $\Phi$ by $\pi$ crosses one zero of $\cos(\Phi-\pi/6)$ and hence one bound-state threshold. For a strong core ($Z_{\rm tree}\gg1$), the same Bessel expansion gives $J_1(Z_{\rm tree})/J_0(Z_{\rm tree})\simeq\tan(Z_{\rm tree}-\pi/4)$, so
\begin{equation}
\tan\theta_c \simeq \frac{3Z_{\rm loop}}{Z_{\rm tree}}\,\tan\!\Big(Z_{\rm tree}-\frac{\pi}{4}\Big)\,,
\label{eq:theta-c}
\end{equation}
where
\begin{equation}
\frac{3Z_{\rm loop}}{Z_{\rm tree}}=\frac{\kappa(r_c^+)}{\kappa(r_c^-)}=\sqrt{\frac{V_{\rm loop}(r_c)}{V_{\rm tree}(r_c)}}\,,\qquad \kappa\equiv\sqrt{2\mu|V|}\,,
\end{equation}
is the ratio of the zero-energy local wavenumbers just outside and just inside the step. Equation~\eqref{eq:theta-c} is the usual phase matching of a wave across an interface between two media: since $|V|$ drops sharply at $r_c$, the outer phase is pinned unless the inner log-derivative is small. With the matched crossover radius of Eq.~\eqref{eq:rc-match}, this ratio is small at $g\gg1$,
\begin{equation}
\frac{3Z_{\rm loop}}{Z_{\rm tree}} = \frac{\sqrt{8\alpha_\psi/\pi}}{(m_A r_c)^2} \ll 1\,.
\end{equation}
Consequently, $\theta_c$ changes rapidly by $\pi$ near each zero of $J_0(Z_{\rm tree})$, which is a tree-level resonance of Eq.~\eqref{eq:att-loopoff}. Between these narrow intervals the phase stays close to a multiple of $\pi$.

For a strong core away from the tree-level resonances, $a_{\rm T}\simeq r_c$ and the pinned core phase satisfies $|\tan\theta_c|\ll1$. Away from the zeros of the leading Bessel terms, we can then neglect the $J_1(Z_{\rm tree})$ contributions in Eq.~\eqref{eq:aeff-att-final} and approximate the core by a hard wall at $r_c$,
\begin{equation}
\frac{a_{\rm TL}}{a_{\rm T}} \simeq \frac{a_{\rm tail}}{r_c}\,\frac{J_{-1/3}(Z_{\rm loop})}{J_{1/3}(Z_{\rm loop})}\,,
\label{eq:att-hier-aeff}
\end{equation}
the attractive counterpart of Eq.~\eqref{eq:rep-hier}. The residual core phase shifts the predicted poles and zeros. For a weak tail ($Z_{\rm loop}\ll1$), expanding Eq.~\eqref{eq:att-hier-aeff} gives
\begin{equation}
\frac{a_{\rm TL}}{a_{\rm T}} \simeq 1 - \frac{3}{16}\,Z_{\rm loop}^2\,, \qquad Z_{\rm loop}\ll1\,,
\label{eq:att-weak}
\end{equation}
since a weak attractive tail pulls the outer node inward and reduces the scattering length. In the hard-wall approximation, the scattering length first vanishes at $Z_{\rm loop}\approx1.87$, the first zero of $J_{-1/3}$, and first diverges at $Z_{\rm loop}\approx2.90$, the first zero of $J_{1/3}$. The two families of resonances in the piecewise model have asymptotic locations
\begin{equation}
Z_{\rm tree} \simeq \Big(n-\frac{1}{4}\Big)\pi \quad (\text{tree-level})\,,
\qquad
Z_{\rm loop} \simeq \Big(n-\frac{1}{12}\Big)\pi \quad (\text{loop-induced})\,,
\label{eq:att-poles}
\end{equation}
where $n=1,2,\dots$. The loop-induced resonances are associated with states whose outermost oscillations lie in the $1/r^5$ tail. In the semiclassical regime, the tail contributes roughly $Z_{\rm loop}/\pi$ to the total count of $(Z_{\rm tree}+Z_{\rm loop})/\pi$ bound $s$-wave states. In the full potential~\eqref{eq:Vfull}, the smooth crossover from the Yukawa core to the tail gives a single resonance comb governed by the total WKB phase.

\section{Attractive channel: averages over the resonance phase}\label{app:att-avg}

In the tail-dominated regime ($Z_{\rm loop}\gg1$), the core enters the scattering length through the phase $\Phi$. With $\vartheta\equiv\Phi-\pi/6$, Eq.~\eqref{eq:att-phase} becomes
\begin{equation}
a_{\rm TL} = \bar a\left(1 - \sqrt{3}\tan\vartheta\right), \qquad \bar a \equiv \frac{a_{\rm tail}}{2}\,.
\end{equation}
Let $F(a_{\rm TL})$ be any function of the scattering length. We want to average $F(a_{\rm TL})$ uniformly over $\vartheta\in(-\pi/2,\pi/2)$, holding $k$ and $a_{\rm tail}$ fixed. At fixed $r_c$, a full period generated by the tail alone ($\Delta Z_{\rm loop}=\pi$) changes $a_{\rm tail}\propto Z_{\rm loop}^{2/3}$ by a relative amount $\simeq2\pi/(3Z_{\rm loop})\ll1$, so holding $a_{\rm tail}$ fixed over one period is accurate to $\mathcal{O}(Z_{\rm loop}^{-1})$. With the Jacobian $|{\rm d}a_{\rm TL}/{\rm d}\vartheta|=\sqrt{3}\,\bar a\sec^2\vartheta$, changing variables to the scattering length gives
\begin{equation}
\big\langle F(a_{\rm TL})\big\rangle_\Phi
= \frac{1}{\pi}\int_{-\pi/2}^{\pi/2}{\rm d}\vartheta\,F\big(\bar a(1-\sqrt{3}\tan\vartheta)\big)
= \int_{-\infty}^{\infty}{\rm d}a\,P(a)\,F(a)\,,
\end{equation}
where
\begin{equation}
P(a) = \frac{\sqrt{3}\,\bar a}{\pi\big[(a-\bar a)^2 + 3\bar a^2\big]}\,.
\end{equation}
The signed scattering length therefore has a Lorentzian distribution centered at $\bar a$ with a half-width of $\sqrt{3}\,\bar a$. Its arithmetic mean is undefined because $P(a)\propto a^{-2}$ at large $|a|$. The average of $\ln|a|$, however, converges.

For $F$ analytic in the upper half-plane and growing sublinearly on the closing semicircle, the contour encloses only the upper pole of $P(z)$, at $z=\bar a(1+i\sqrt{3})$. The residue of $P(z)F(z)$ gives
\begin{equation}
\big\langle F(a_{\rm TL})\big\rangle_\Phi = F\big(\bar a(1+i\sqrt{3})\big) = F\big(a_{\rm tail}\,e^{i\pi/3}\big)\,.
\label{eq:att-avg-residue}
\end{equation}
Taking the real part for $F(z)=\ln z$ gives $\langle\ln|a_{\rm TL}|\rangle_\Phi=\ln a_{\rm tail}$ [Eq.~\eqref{eq:att-logavg}]. The small contour indentation around the logarithmic singularity at $z=0$ gives a vanishing contribution. For $k>0$, the branch point of $F(z)=\ln(1-ikz)$ lies at $z=-i/k$, so Eq.~\eqref{eq:att-avg-residue} also gives
\begin{align}
\big\langle\ln\big(1+k^2a_{\rm TL}^2\big)\big\rangle_\Phi
&= 2\,{\rm Re}\,\big\langle\ln\big(1-ik\,a_{\rm TL}\big)\big\rangle_\Phi \nonumber\\
&= 2\ln\big|1 - ik\,a_{\rm tail}\,e^{i\pi/3}\big|
= \ln\big(1 + \sqrt{3}\,k\,a_{\rm tail} + k^2a_{\rm tail}^2\big)\,.
\end{align}
Applying these logarithmic averages to Eq.~\eqref{eq:sigma_k} gives the geometric mean~\eqref{eq:att-typ-k}. At small $k$ it decreases linearly from its zero-energy value,
\begin{equation}
\bar\sigma(k)\simeq4\pi a_{\rm tail}^2\big(1-\sqrt{3}\,k\,a_{\rm tail}\big)\,.
\end{equation}
The linear term comes from the resonances. Near each pole $|a_{\rm TL}|$ grows without bound, and the Lorentzian tail $P(a)\simeq\sqrt{3}\,\bar a/(\pi a^2)$ places a fraction $\simeq\sqrt{3}\,k\,a_{\rm tail}/\pi$ of the phase period at $|a_{\rm TL}|>1/k$. There the cross section is capped at the $s$-wave unitarity limit $4\pi/k^2$ instead of growing as $4\pi a_{\rm TL}^2$. At a single parameter point the finite-$k$ correction is only $\mathcal{O}(k^2a_{\rm TL}^2)$, but some part of the comb is always saturated; therefore, this explains why the typical cross section falls linearly with $k$.

For the arithmetic phase average, we use the real-axis representation
\begin{equation}
\sigma(a)=\frac{4\pi}{k^2}\,{\rm Re}\left(\frac{-ika}{1-ika}\right),\qquad a\in\mathbb{R}\,.
\end{equation}
The rational function inside $\mathrm{Re}$ is analytic in the upper half-plane, so Eq.~\eqref{eq:att-avg-residue} yields
\begin{equation}
\langle\sigma\rangle_\Phi = \frac{2\pi a_{\rm tail}}{k}\,\frac{\sqrt{3} + 2k\,a_{\rm tail}}{1 + \sqrt{3}\,k\,a_{\rm tail} + k^2a_{\rm tail}^2}\,.
\end{equation}
Narrow resonance peaks dominate this average, which diverges as $2\pi\sqrt{3}\,a_{\rm tail}/k$ when $k\to0$.

\section{Sommerfeld factor}\label{app:sommerfeld}

Equations~\eqref{eq:S-rep-final} and~\eqref{eq:S-att-final} give the exact zero-energy $s$-wave Sommerfeld factors of the repulsive and attractive piecewise potentials at any $r_c$ (see also Ref.~\cite{Ferrante:2025lbs}). We write $S_{\rm TL}$ for the factor with the loop included and $S_{\rm T}$ for the tree-level result.

As in elastic scattering, the loop tail changes the Sommerfeld factor non-perturbatively, through $Z_{\rm loop}$ rather than $\alpha_\psi$. Unlike elastic scattering, however, its effect has opposite signs in the two channels, because $S$ measures the wavefunction at the origin rather than the size of the interaction region. In the repulsive channel, the tail is a second barrier that the pair must tunnel through to reach the origin, so the loop suppresses annihilation exponentially, $S_{\rm TL}/S_{\rm T}\propto Z_{\rm loop}^{5/3}e^{-2Z_{\rm loop}}$ [Eq.~\eqref{eq:rep-hier-S}], even though the same tail enhances elastic scattering. In the attractive channel, the tail pulls the wavefunction inward and supports its own resonances, so for a strong core $S_{\rm TL}/S_{\rm T}$ grows as $Z_{\rm loop}^{5/3}$ between the loop-induced poles [Eq.~\eqref{eq:att-hier-S}].

\subsection{Repulsive case}
For a repulsive core alone, taking $Z_{\rm loop}\to0$ in Eq.~\eqref{eq:S-rep-final} gives
\begin{equation}
S_{\rm T} = \frac{1}{I_0(Z_{\rm tree})^2}\,,
\label{eq:rep-loopoff-S}
\end{equation}
which is exponentially suppressed at strong coupling, $S_{\rm T}\simeq 2\pi Z_{\rm tree}\,e^{-2Z_{\rm tree}}$ for $Z_{\rm tree}\gg1$. Taking $Z_{\rm tree}\to0$ at fixed $r_c$ leaves a free inner region and gives
\begin{equation}
S_{\rm TL} \to \frac{2^{4/3}}{\Gamma(1/3)^2\,Z_{\rm loop}^{4/3}\,I_{-2/3}(Z_{\rm loop})^2}
\;\xrightarrow{Z_{\rm loop}\gg1}\;
\frac{2^{7/3}\pi}{\Gamma(1/3)^2\,Z_{\rm loop}^{1/3}}\,e^{-2Z_{\rm loop}}\,.
\label{eq:rep-treeoff-S}
\end{equation}
When both barriers are opaque ($Z_{\rm tree},Z_{\rm loop}\gg1$), Eq.~\eqref{eq:S-rep-final} becomes
\begin{equation}
S_{\rm TL} \simeq \frac{36\pi^2}{2^{2/3}\,\Gamma(1/3)^2}\,\frac{Z_{\rm loop}^{5/3}\,Z_{\rm tree}^{3}}{(3Z_{\rm loop}+Z_{\rm tree})^2}\;e^{-2(Z_{\rm loop}+Z_{\rm tree})}\,,
\label{eq:rep-S-np}
\end{equation}
so for $Z_{\rm tree}\gg Z_{\rm loop}\gg1$ the loop-to-tree ratio depends on $Z_{\rm loop}$ alone,
\begin{equation}
\frac{S_{\rm TL}}{S_{\rm T}} \simeq \frac{18\pi}{2^{2/3}\,\Gamma(1/3)^2}\,Z_{\rm loop}^{5/3}\,e^{-2Z_{\rm loop}}\,.
\label{eq:rep-hier-S}
\end{equation}

The core and tail both contribute to tunneling to the origin. At leading exponential order, their actions add,
\begin{equation}
\frac{R(0)}{R_{\rm free}(0)} \sim \exp\!\left(-\int_0^\infty{\rm d}r\,\sqrt{2\mu V(r)}\right) = e^{-(Z_{\rm loop}+Z_{\rm tree})}\,,
\end{equation}
so $S_{\rm TL}$ carries the suppression $e^{-2(Z_{\rm loop}+Z_{\rm tree})}$. For elastic scattering, an opaque tail sets the outer reflection radius and screens the core, giving $a_{\rm TL}\simeq a_{\rm tail}$ [Eq.~\eqref{eq:rep-hier}]. The repulsive tail can therefore enhance the elastic cross section while suppressing annihilation exponentially.

\subsection{Attractive case}
In the attractive channel, the wavefunction accumulates phase through the core and tail. With the loop off, Eq.~\eqref{eq:S-att-final} gives $S_{\rm T}=1/J_0(Z_{\rm tree})^2$, which diverges at the tree-level resonances. Turning off the core at fixed $r_c$ gives
\begin{equation}
S_{\rm TL} \to \frac{2^{4/3}}{\Gamma(1/3)^2\,Z_{\rm loop}^{4/3}\,J_{-2/3}(Z_{\rm loop})^2}\,,
\label{eq:att-treeoff-S}
\end{equation}
with poles at the zeros of $J_{-2/3}$, as in Eq.~\eqref{eq:att-treeoff}. For a strong core with $3Z_{\rm loop}/Z_{\rm tree}\ll1$, the phase is pinned to a multiple of $\pi$ away from the narrow tree-level resonances (Appendix~\ref{app:att-phase}). Neglecting the core-phase correction then gives
\begin{equation}
\frac{S_{\rm TL}}{S_{\rm T}} \simeq \frac{9\,Z_{\rm loop}^{2/3}}{2^{2/3}\,\Gamma(1/3)^2\,J_{1/3}(Z_{\rm loop})^2}
\;\xrightarrow{Z_{\rm loop}\gg1}\;
\frac{9\pi\,Z_{\rm loop}^{5/3}}{2^{5/3}\,\Gamma(1/3)^2\,\sin^2\!\big(Z_{\rm loop}+\tfrac{\pi}{12}\big)}\,,
\label{eq:att-hier-S}
\end{equation}
The approximate ratio has poles at the loop-induced resonances~\eqref{eq:att-poles} and scales as $Z_{\rm loop}^{5/3}$ between them. Close to the poles, the residual core phase matters for their positions.

\bibliographystyle{JHEP}
\bibliography{mainNotes}

\end{document}